\documentclass[trackchanges]{aastex701}
\usepackage{makecell} 
\usepackage{multirow}
\usepackage{graphicx}
\usepackage{subcaption}
\usepackage{xcolor}
\usepackage{multirow}
\usepackage{booktabs}

\begin{document}

\title{ Large Solar Flare Prediction Using Multimodal Fusion Models with High-energy-density Parameters and Nonpotentiality-parameter Maps }

\author[orcid=0000-0003-0229-3989]{Yanfang Zheng}
\affiliation{School of Computer Science, Jiangsu University of Science and Technology, Zhenjiang 212100, People’s Republic of China}
\affiliation{State Key Laboratory of Solar Activity and Space Weather, National Space Science Center, Chinese Academy of Sciences, Beijing 100190, People’s Republic of China}
\email{zyf062856@163.com}  

\author[orcid=0009-0006-5294-3571]{Honglei Jin} 
\affiliation{School of Computer Science, Jiangsu University of Science and Technology, Zhenjiang 212100, People’s Republic of China}
\email{hongleijin53@gmail.com}

\author[orcid=0000-0001-6655-1743]{Ting Li}
\affiliation{State Key Laboratory of Solar Activity and Space Weather, National Space Science Center, Chinese Academy of Sciences, Beijing 100190, People’s Republic of China}
\email{liting@nssc.ac.cn}

\author[orcid=0000-0003-0397-4372]{Xuebao Li}
\affiliation{School of Computer Science, Jiangsu University of Science and Technology, Zhenjiang 212100, People’s Republic of China}
\affiliation{State Key Laboratory of Solar Activity and Space Weather, National Space Science Center, Chinese Academy of Sciences, Beijing 100190, People’s Republic of China}
\email{lixuebaozhengyanfang@gmail.com}

\correspondingauthor{Ting Li\\
	\href{mailto:liting@nssc.ac.cn}{liting@nssc.ac.cn}}

\correspondingauthor{Xuebao Li\\
	\href{mailto:lixuebaozhengyanfang@gmail.com}{lixuebaozhengyanfang@gmail.com}}

\author[orcid=0009-0000-6353-5473]{Xuefeng Li} 
\affiliation{School of Automation, Jiangsu University of Science and Technology, Zhenjiang 212100, People’s Republic of China}
\email{3126891356@qq.com}

\author[orcid=0009-0004-9110-0425]{Yongshang Lv} 
\affiliation{School of Computer Science, Jiangsu University of Science and Technology, Zhenjiang 212100, People’s Republic of China}
\email{}

\author[orcid=0009-0005-2367-9647]{ZiXian Wu} 
\affiliation{School of Computer Science, Jiangsu University of Science and Technology, Zhenjiang 212100, People’s Republic of China}
\email{}

\author[orcid=0009-0005-0190-9261]{Xuran Ma} 
\affiliation{School of Computer Science, Jiangsu University of Science and Technology, Zhenjiang 212100, People’s Republic of China}
\email{}

\author[orcid=0009-0008-1279-1870]{Xusheng Huang} 
\affiliation{School of Computer Science, Jiangsu University of Science and Technology, Zhenjiang 212100, People’s Republic of China}
\email{}

\author[orcid=0000-0002-7149-0997]{Zamri Zainal Abidin} 
\affiliation{Department of Physics, Faculty of Science, Radio Cosmology Lab, Centre for Astronomy and Astrophysics Research, Universiti Malaya, Kuala Lumpur 50603, Malaysia}
\affiliation{National Centre for Particle Physics, Universiti Malaya, Kuala Lumpur 50603, Malaysia}
\email{}

\author[orcid=0000-0002-1320-8711]{Noraisyah Mohamed Shah} 
\affiliation{Department of Electrical Engineering, Faculty of Engineering, University of Malaya, Kuala Lumpur 50603, Malaysia}
\email{}

\author[orcid=0009-0008-3799-2353]{Jialin Li} 
\affiliation{School of Computer Science, Jiangsu University of Science and Technology, Zhenjiang 212100, People’s Republic of China}
\email{}

\author[orcid=0009-0001-6084-5430]{Jiancheng Xu} 
\affiliation{School of Computer Science, Jiangsu University of Science and Technology, Zhenjiang 212100, People’s Republic of China}
\email{}





\begin{abstract}
	
Previous studies show that the high photospheric free energy density (HED) region is closely related to solar flares and that HED parameter-based models perform well in flare prediction.
However, HED parameters may not fully represent spatial structure within the region.
To capture spatial features, we pioneer nonpotentiality-parameter (NP) maps for flare prediction. 
Using four data sets (HED parameters, NP maps, SHARP parameters, and SHARP magnetograms), we develop a parameter-based Transformer, an image-based MViT, and two multimodal fusion models for $\ge$M-class flare prediction within 24 hr, and then compare model performance across different data inputs.
For the probability-weighted fusion model, we apply SHAP and Grad-CAM++ to explain its member models.
The main results are as follows:
(1) NP map-based models outperform SHARP magnetogram-based models.
(2) Models using HED parameters and NP maps both outperform those using SHARP parameters and magnetograms.
HED parameter-based and SHARP parameter-based models outperform corresponding image-based models.
(3) Using HED parameters and NP maps, the probability-weighted fusion model achieves the highest performance, with TSS and BSS values of $0.774\pm0.056$ and $0.616\pm0.056$, respectively.
(4) SHAP analysis shows that $E_{\mathrm{free}}$ has the greatest impact on Transformer predictions.
(5) Grad-CAM++ values of four types of NP maps show moderate correlations with $E_{\mathrm{free}}$, and weak correlations with other HED parameters, indicating partial overlap in information represented by NP maps and HED parameters.
Together with the improved performance of the fusion model, these results suggest that NP maps may provide spatial structural information not fully represented by HED parameters.

\end{abstract}



\section{Introduction}

Solar flares are among the most violent eruptive phenomena in the solar atmosphere, driven by the rapid release of magnetic free energy during magnetic reconnection.
Solar flares release enormous energy, accompanied by plasma heating, mass ejections, and high-energy particle production, exhibiting strongly impulsive behavior and rapid dynamical evolution\citep{shibata2011}.
Intense radiation emitted by solar flares can induce significant perturbations in the near-Earth ionospheric and space electromagnetic environments. 
Major flares may lead to radio communication disruptions, reduced accuracy of satellite navigation, and increased radiation risk\citep{Buzulukova2022SpaceWeatherRisks, Xue2024SpaceWeatherTransportation}.
Therefore, reliable forecasting of solar flares is essential for ensuring the safety and reliability of spaceborne systems.

In recent years, satellite missions have accumulated a large amount of solar flare observational data.
The Space-Weather HMI Activity Region Patches (SHARP; \citeauthor{Bobra2014} \citeyear{Bobra2014}) data, provided by the Helioseismic and Magnetic Imager (HMI; \citeauthor{HMISchou2012} \citeyear{HMISchou2012}) aboard the Solar Dynamics Observatory (SDO; \citeauthor{SDOPesnell2012} \citeyear{SDOPesnell2012}), contain magnetic field parameters and active region (AR) magnetograms.
This data product has been widely applied in solar flare prediction studies and has led to notable progress.
Previous studies of solar flare prediction have employed machine-learning methods based on SHARP magnetic-field parameters, including k-nearest neighbors, multilayer perceptrons (MLPs), support vector machines, and random forests algorithms \citep{Bobra2015, Liu2017, Lim2019, Sinha2022}.
Subsequently, long short-term memory (LSTM) networks were employed to capture the temporal dependencies of magnetic field parameters for solar flare prediction \citep{Liu2019LSTM, Chen2019SW, Jiao2020SW, Wang2020LSTM}.
In addition, Transformers have been applied to solar flare prediction.
These models leverage self-attention mechanisms to capture global dependencies among SHARP magnetic field parameters and achieve competitive predictive performance \citep{Abduallah2023, PelkumDonahue2024}.
With advances in deep learning for image recognition, researchers began using SHARP AR magnetograms as inputs to deep learning models for solar flare prediction.
\citet{Li_2020APJ} developed a deep convolutional neural network (CNN) using SHARP AR magnetograms as input to predict $\ge$C-class and $\ge$M-class solar flares within 24 hr.
\citet{Deng_2021} developed a hybrid CNN using AR magnetograms for solar flare prediction.
Subsequently, \citet{Guastavino2022} combined CNNs and LSTMs for solar flare prediction using sequences of AR magnetograms.
\citet{Li_2025} applied Vision Transformer (ViT) and Multiscale Vision Transformer (MViT) to solar flare prediction, achieving superior performance over conventional CNN-based methods.

Recently, multimodal fusion has been increasingly adopted in solar flare prediction to integrate information from different data modalities.
Existing studies primarily adopt feature-level and decision-level fusion strategies.
Feature-level fusion typically first extracts features of each modality through different subnetworks, and then integrates them at an intermediate layer \citep{SHAO2026104103}.
For example, \citet{Li2024STCNet} used a feature-level fusion approach for solar flare prediction. They used a Swin Transformer to extract features from line-of-sight (LOS) magnetograms and a one-dimensional CNN to extract features from magnetic field parameters. The two extracted features were then fused at feature level to feed a classifier for the final prediction. The fusion model outperformed the Swin Transformer using LOS magnetograms.
\citet{DoriaRosales2026} proposed a multimodal deep learning model with feature-level fusion. The fusion model combines features extracted from solar multi-wavelength observation data with scalar features for short-term solar flare prediction.
Decision-level fusion generates the final decision by combining the prediction results of independently processed modalities \citep{SHAO2026104103}.
\citet{van_der_Sande_2023} developed prediction models based on full-disk magnetograms and scalar features. They adopted the median of the predicted probabilities from multiple models as the final prediction.
In addition, some studies have combined the probabilistic outputs of multiple models using methods such as probability-weighted fusion or probability averaging to improve predictive performance (e.g., \citealp{Guerra2015,Guerra2020,Pandey2022}).
These studies indicate that multimodal fusion strategies can integrate information from different data modalities and have the potential to further improve predictive performance.

Despite considerable progress in the aforementioned solar flare prediction studies based on SHARP magnetic field parameters and AR magnetograms, these data are mostly derived at the scale of entire ARs.
The magnetic structure in the core area of an AR is considered as an important factor influencing the occurrence of large solar flares \citep{Schrijver_2007, Schrijver_2009, SunXudong_2015}. 
The data derived at the scale of entire ARs may not reslove flare-related signatures directly\citep{Barnes_2016, Toriumi_2019}.
Accordingly, several studies began to focus on the core regions of ARs.
\citet{SunHu} constructed local features from the polarity inversion line (PIL) region for solar flare prediction. They found that models using local features outperformed those using SHARP parameters.
\citet{Wang_2019} applied a high-gradient PIL mask to reweight the original SHARP parameters, which improved the prediction performance of solar flares.
\citet{LiTing_2024} demonstrated that the high photospheric free energy density (high-energy-density, hereafter HED) region can represent the flare-related core area of ARs. 
They analyzed key magnetic field parameters within this region, and found that these parameters are strongly correlated with flare intensity. 
In addition, they found that the combination of total photospheric free magnetic energy density $E_\mathrm{free}$ and mean unsigned current helicity $h_c$ can effectively distinguish between C-class and M/X-class flaring ARs.
Based on HED parameters proposed by \citet{LiTing_2024}, \citet{Li_2024} demonstrated that models using HED parameters outperform those using SHARP parameters in both categorical and probabilistic prediction.
Nevertheless, the HED parameters are regional averages or total values of the corresponding parameters and may not fully characterize their spatial structural information.
In order to include the spatial structural information of nonpotentiality parameters, we introduce nonpotentiality-parameter (NP) maps to forecast $\ge$M-class flares for the first time.

In this paper, we use the HED region as a proxy for the AR core region.
Based on the HED region, we construct an HED parameter data set and an NP map data set.
In addition, we construct a SHARP parameter data set and a SHARP magnetogram data set.
The ARs contained in the four data sets are identical in terms of their National Oceanic and Atmospheric Administration (NOAA) AR numbers.
Our study focuses on the binary classification task of predicting whether an AR will produce a $\ge$M-class flare within 24 hr.
We develop a parameter-based Transformer model and an image-based MViT model to forecast $\ge$M-class flares within 24 hr.
First, we compare the predictive performance of models using HED parameters, SHARP parameters, NP maps, and SHARP magnetograms to evaluate the effectiveness of different data inputs for solar flare prediction.
Next, we develop a cross-attention fusion model and a probability-weighted fusion model based on HED parameters and NP maps for solar flare prediction.
Finally, for the probability-weighted fusion model, we apply Shapley Additive exPlanations (SHAP; \citeauthor{lundberg2017unifiedapproachinterpretingmodel} \citeyear{lundberg2017unifiedapproachinterpretingmodel}) and Grad-CAM++ \citep{Chattopadhay_2018} to explain its ensemble members, namely the Transformer model using HED parameters and the MViT model using NP maps.
The rest of this article is organized as follows. The data are described in Section \ref{sec:data}; the method is introduced in Section \ref{sec:method}. The results are presented in Section \ref{sec: Results}, and the conclusions and discussions are provided in Section \ref{sec:Conclusions and Discussions}.

\section{Data} \label{sec:data}

We construct four kinds of data sets using SHARP magnetograms, SHARP parameters, HED parameters, and NP maps.
The SHARP magnetogram data set contains vector magnetograms in the Cylindrical Equal-Area (CEA) projection provided by SDO/HMI. These vector magnetograms consist of three magnetic field components Br, Bt, and Bp \citep{Bobra2014,Bobra2015}.
The SHARP parameter data set consists of 10 magnetic field parameters selected from the 25 provided by the SHARP data product \citep{Bobra2015}. 
These parameters have been demonstrated to be effective for solar flare prediction in previous studies \citep{Liu2017,Tang_2021,Zheng2023QinWeishu}.
Table~\ref{tab:sharp_params} lists the physical descriptions and the corresponding formulas of the 10 selected SHARP parameters, namely TOTUSJZ, TOTUSJH, TOTPOT, ABSNJZH, SAVNCPP, USFLUX, AREA\_ACR, MEANPOT, R\_VALUE, and SHRGT45.
The HED parameter data set comprises magnetic field parameters of the HED region.
We employ the same six HED parameters as used in the study of \citet{Li_2024}.
Table~\ref{tab:hed_params} lists the physical descriptions and corresponding formulas of the six HED parameters, namely $E_{\mathrm{free}}$, $\Psi$, $J_{z}$, $h_{c}$, $\alpha$, and $\nabla B_{h}$. 
Consistent with the study of \citet{LiTing_2024}, we focus our research on ARs containing HED regions.
Following the threshold criterion adopted by \citet{LiTing_2024}, we define regions where the photospheric free energy density $\rho_{\mathrm{free}} \geq 2.0 \times 10^{4}\ \mathrm{erg\ cm^{-3}}$ as HED regions.
By analyzing the spatial distribution of photospheric free energy density in each AR, we find that ARs producing flares below the C-class level and non-flaring ARs generally do not contain regions meeting the above threshold criterion. 
Therefore, we exclude ARs producing flares below the C-class level and non-flaring ARs from the scope of this study.

\begin{figure*}
	\centering
	
	\begin{subfigure}{0.24\textwidth}
		\centering
		\includegraphics[width=\textwidth]{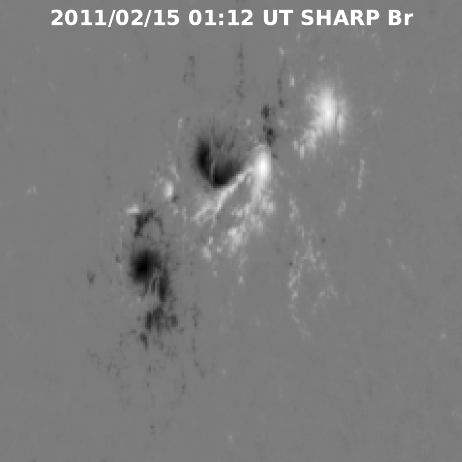}
		\caption{}
	\end{subfigure}
	\begin{subfigure}{0.24\textwidth}
		\centering
		\includegraphics[width=\textwidth]{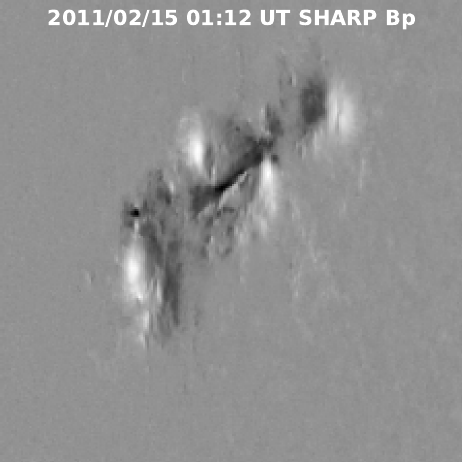}
		\caption{}
	\end{subfigure}
	\begin{subfigure}{0.24\textwidth}
		\centering
		\includegraphics[width=\textwidth]{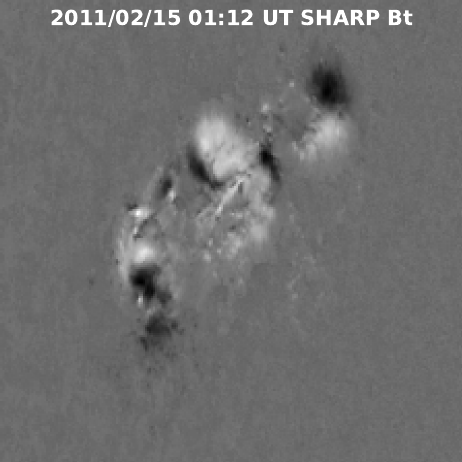}
		\caption{}
	\end{subfigure}
	
	\vspace{0.5em}
	
	\begin{subfigure}{0.24\textwidth}
		\centering
		\includegraphics[width=\textwidth]{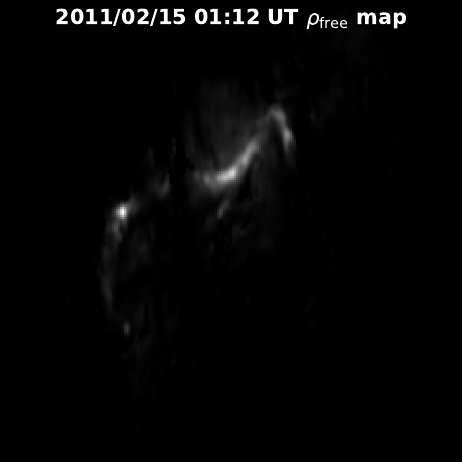}
		\caption{}
	\end{subfigure}
	\begin{subfigure}{0.24\textwidth}
		\centering
		\includegraphics[width=\textwidth]{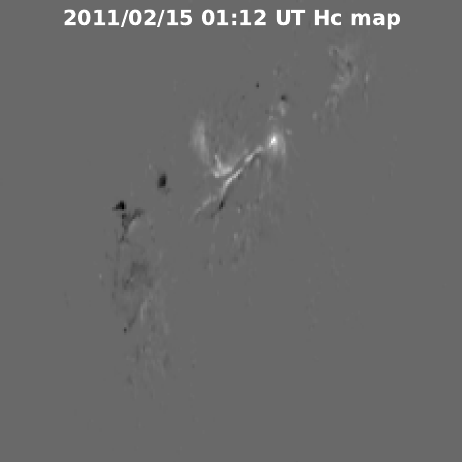}
		\caption{}
	\end{subfigure}
	\begin{subfigure}{0.24\textwidth}
		\centering
		\includegraphics[width=\textwidth]{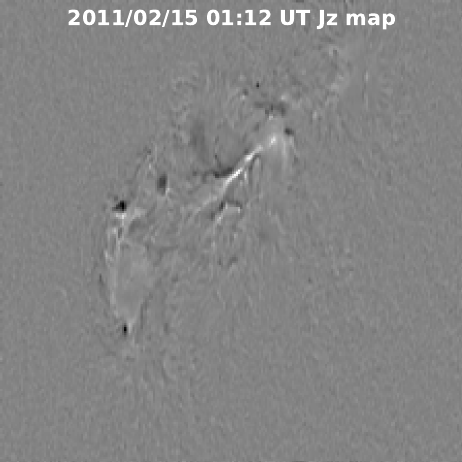}
		\caption{}
	\end{subfigure}
	\begin{subfigure}{0.24\textwidth}
		\centering
		\includegraphics[width=\textwidth]{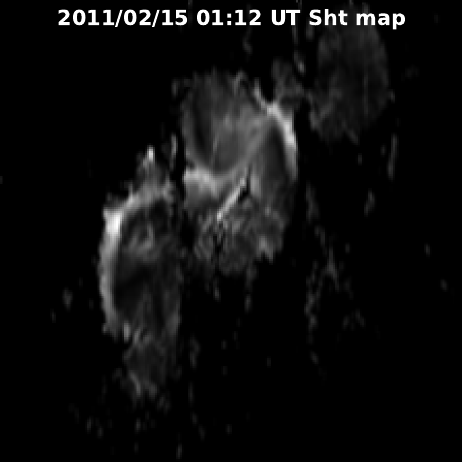}
		\caption{}
	\end{subfigure}
	
	\caption{This figure presents the SHARP vector magnetograms and four NP maps of AR 11158. AR 11158 produced an X-class solar flare at 01:12 on 2011 February 15. Panels (a), (b), and (c) show the SHARP vector magnetograms of three magnetic field components Br, Bp, and Bt. Panels (d)–(g) present the $\rho_{\mathrm{free}}$, Hc, Jz, and Sht maps, respectively.}
	\label{fig:sharp_hed}
\end{figure*}

The NP map data set comprises four types of NP maps derived from the SHARP vector magnetograms, namely photospheric free energy density ($\rho_{\mathrm{free}}$) maps, magnetic shear angle (Sht) maps, vertical current density (Jz) maps, and current helicity (Hc) maps.
These NP maps represent the two-dimensional spatial distributions of physical quantities, whereas the HED parameters are derived from the spatial integration or average values of physical quantities over the HED region.
For instance, $E_{\mathrm{free}}$ is obtained by spatial integration implemented as a pixel-wise summation of $\rho_{\mathrm{free}}$ over the HED region, whereas the $\rho_{\mathrm{free}}$ maps represent the spatial distribution of $\rho_{\mathrm{free}}$.
Similarly, Sht, Jz, and Hc maps also represent the spatial distributions of the corresponding physical quantities.
In contrast, the mean characteristic twist parameter $\alpha$ and the mean horizontal gradient of horizontal field $\nabla B_{h}$ are global scalar magnetic field parameters without associated spatial distributions, and therefore no corresponding maps are generated.
Figure \ref{fig:sharp_hed} presents the SHARP magnetograms and the four types of NP maps for AR 11158.
It can be seen that high $\rho_{\mathrm{free}}$ is concentrated along the PIL of the AR. Strong current and current helicity exhibit sigmoid-like structures and imply the existence of flux rope in this AR.

Building upon the data set of \citet{Li_2024}, which contains 286 flaring ARs from 2010 June 30 to 2022 December 31, this study further incorporates flaring ARs from 2023 January 1 to 2024 June 30.
The flare information is labeled according to flare event catalogs provided by the Geostationary Operational Environmental Satellite (GOES) and the Solar Geophysical Data solar event reports\footnote{\url{http://www.solarmonitor.org/index.php}}.
For each AR, we extract data from a 24-hr window preceding the solar flare.
To ensure sufficient variability between the closest AR samples, all kinds of data are collected at 36-minute intervals, yielding 40 samples per AR.
The data acquisition procedure follows the methods of \citet{Li_2020APJ} and \citet{Zheng2023MNRAS}, as detailed below:
(1) If C-class, M-class, or X-class flares occur within the 24 hr period, the corresponding label is assigned to the AR.
(2) If multiple flare events of different classes occur within 24 hr of the observation, the label is determined by the highest-class flare.
(3) Events classified as $\ge$M class (M or X) are defined as positive samples, while C-class flares are defined as negative samples.
All kinds of data sets constructed in this study contain the same 473 ARs, comprising 280 C-class, 172 M-class, and 21 X-class ARs.

We adopt an AR-based cross-validation (CV) strategy to partition four kinds of data sets into training, validation, and testing sets \citep{Li_2020APJ,Zheng2023MNRAS}.
Specifically, within each kind of data set, all ARs are first grouped by flare class (C, M, or X).
Within each class, the ARs are randomly shuffled and split into training, validation, and testing sets with ratios of 60\%, 20\%, and 20\%, respectively.
Finally, the training, validation, and testing sets for each class are merged to form a CV data set.
We repeat the procedure 10 times with different random seeds, producing 10 independent CV data sets (indexed 0–9) for each kind of data set.
This strategy ensures that, within each CV data set, there is no overlap of ARs or their corresponding samples among the training, validation, and testing sets.
Table~\ref{tab:cv_distribution} presents the distributions of samples and ARs in one of the 10 CV data sets.
The distributions of the remaining nine data sets are identical to those shown in the table.
Notably, the corresponding CV data sets across the four kinds of data sets are aligned, which share identical distributions of ARs.
Due to the varying scales of the SHARP and HED parameters, we standardize the data using the mean and standard deviation computed from the training set. The same training-set mean and standard deviation are then used to standardize the validation and testing sets \citep{Jiao2020SW}.

\begin{deluxetable}{lll}
	\tablewidth{0pt}
	\tablecaption{Description and Formula of SHARP Parameters \label{tab:sharp_params}}
	\tablehead{
		\colhead{Parameters} & \colhead{Description} & \colhead{Formula}
	}
	\startdata
	TOTUSJZ & Total unsigned vertical current & $J_{{\rm z,total}} = \sum |J_{\rm Z}|\,dA$ \\
	TOTUSJH & Total unsigned current helicity & $H_{{\rm C,total}} \propto \sum |B_{\rm Z} \cdot J_{\rm Z}|$ \\
	TOTPOT & Total photospheric magnetic free energy density & $\rho_{\rm tot} \propto \sum (B^{\rm Obs} - B^{\rm Pot})^2 \, dA$ \\
	ABSNJZH & Absolute value of the net current helicity & $H_{{\rm C,abs}} \propto \left|\sum B_{\rm Z} \cdot J_{\rm Z}\right|$ \\
	SAVNCPP & Sum of the modulus of the net current per polarity & $J_{{\rm Z,sum}} \propto \left|\sum_{B_{\rm Z}^+} J_{\rm Z}\, dA\right| + \left|\sum_{B_{\rm Z}^-} J_{\rm Z}\, dA\right|$ \\
	USFLUX & Total unsigned flux & $\varphi = \sum |B_{\rm Z}| \, dA$ \\
	AREA\_ACR & Area of strong field pixels in the active region & $\mathrm{Area} = \sum \mathrm{Pixels}$ \\
	MEANPOT & Mean photospheric magnetic free energy & $\overline{\rho} \propto \frac{1}{N} (B^{\rm Obs} - B^{\rm Pot})^2$ \\
	R\_VALUE & Sum of flux near polarity inversion line & $\varphi = \sum |B_{\rm LoS}|\, dA \ \mathrm{within\ R\ mask}$ \\
	SHRGT45 & Fraction of area with shear $> 45^\circ$ & $\mathrm{Area\ with\ shear > 45^\circ / total\ area}$ \\
	\enddata
\end{deluxetable}

\begin{deluxetable}{lll}
	\tablewidth{0pt}
	\tablecaption{Description and Formula of HED Parameters \label{tab:hed_params}}
	\tablehead{
		\colhead{Parameters} & \colhead{Description} & \colhead{Formula}
	}
	\startdata
	$E_{\rm free}$ & Total photospheric free energy density & $E_{\rm free} = \sum p_{\rm free} dA$ \\
	$\Psi$ & Mean shear angle & $\Psi = \arccos \frac{B_{\rm obs} \cdot B_{\rm pot}}{|B_{\rm obs} B_{\rm pot}|}$ \\
	$J_{z}$ & Mean unsigned vertical current density & $J_{z} = \frac{1}{\mu_0 N} \sum \left|\frac{\partial B_y}{\partial x} - \frac{\partial B_x}{\partial y}\right|$ \\
	$h_{c}$ & Mean unsigned current helicity & $h_{c} = \frac{\mu_0}{N} \sum |B_{z} J_{z}|$ \\
	$\alpha$ & Mean characteristic twist parameter & $\alpha = \mu_0 \frac{\sum J_{z} B_{z}}{\sum B_{z}^2}$ \\
	$\nabla B_h$ & Mean horizontal gradient of horizontal field & $\nabla B_h = \frac{1}{N} \sum \sqrt{\left(\frac{\partial B_h}{\partial x}\right)^2 + \left(\frac{\partial B_h}{\partial y}\right)^2}$ \\
	\enddata
\end{deluxetable}

\begin{deluxetable}{lcccc}
	\tablewidth{0pt}
	\tablecaption{Distributions of Samples and ARs in One of the 10 CV Data Sets \label{tab:cv_distribution}}
	\tablehead{
		\colhead{Data Set} & \colhead{AR Numbers} & \colhead{C-Class Sample/AR} & \colhead{M-Class Sample/AR} & \colhead{X-Class Sample/AR}
	}
	\startdata
	Training set   & 283 & 6720 / 168  & 4120 / 103 & 480 / 12 \\
	Validation set & 94  & 2240 / 56   & 1360 / 34  & 160 / 4  \\
	Testing set    & 96  & 2240 / 56   & 1440 / 35  & 200 / 5  \\
	Total          & 473 & 11200 / 280 & 6880 / 172 & 840 / 21 \\
	\enddata
\end{deluxetable}

\section{Method} \label{sec:method}

We develop a parameter-based Transformer model and an image-based MViT model for solar flare prediction.
We then leverage the architectures of these two models to build a cross-attention fusion model. 
Moreover, we treat the Transformer model and the MViT model as ensemble members and propose a probability-weighted fusion model.

\subsection{Prediction Models Based on HED Parameters and SHARP Parameters} \label{subsec:Transformer}

We develop a parameter-based Transformer model for solar flare prediction, building upon the architecture proposed by \citet{Li_2024}.
The model takes either SHARP parameters or HED parameters as input.
The input sequence for the Transformer model is represented as $[X_{t-T+1}, X_{t-T+2}, \dots, X_{t-1}, X_t]$,
where $X_t$ denotes the input captured at time $t$, $X_{t-1}$ denotes the input captured at time $t-1$, and $T$ designates the time step length.
In this study, the time step length is set to 40.
The model employs a patch embedding layer and a patch encoder layer to transform the input sequence into feature representations that can be processed by the Transformer model.
The resulting sequence features are then fed into the Transformer encoder blocks.
We use four Transformer encoder blocks in total, and each block consists of a multi-head attention (MHA) layer, two add layers, a batch normalization (BN) layer, and an MLP module.
First, the MHA layer computes attention weights within the sequence features, capturing long-range dependencies among sequence elements \citep{vaswani2023attentionneed}.
The first add layer implements a residual connection by summing the input and output of the MHA layer, which facilitates model optimization and training \citep{he2015deepresiduallearningimage}.
The BN layer then performs normalization to stabilize the feature distribution and facilitate faster convergence.
Subsequently, the MLP module then executes nonlinear transformations to enhance representational comprehensiveness.
The MLP module consists of two dense layers and two dropout layers.
Finally, the second add layer implements a residual connection by summing the input of the BN layer and the output of the MLP module. 
The resulting output is then fed to the next Transformer encoder block.
After passing through multiple Transformer encoder blocks, the output sequence features are processed first by a BN layer and a dropout layer. 
Subsequently, a flatten layer reshapes the sequence into a one-dimensional vector, which is then fed into a dense layer for linear transformation. 
Finally, the output layer uses a softmax activation function to produce the predicted probabilities of $<$M-class and $\ge$M-class solar flares.

\subsection{Prediction Models Based on NP Maps and SHARP Magnetograms} \label{subsec:MViT}

The image-based prediction model employed in this work is a MViT model \citep{Li_2022_CVPR}.
The MViT model takes either NP maps or SHARP magnetograms as input.
For each AR, SHARP magnetograms and four types of NP maps are each organized into a 40-frame sequence with a temporal interval of 36 minutes.
Subsequently, we downsample each 40-frame sequence by selecting frames at 72-minute intervals, from the frame closest to the flare onset backward to earlier frames,  obtaining a 16-frame sequence that meets the temporal input requirements of MViT.
To match the input format of the pretrained MViT model, we also adjust the image format during preprocessing accordingly.
NP maps and SHARP magnetograms are resized to a resolution of $224 \times 224$ pixels.
For the SHARP magnetograms, each sample comprises three magnetic field components (Br, Bp, and Bt), corresponding to three magnetograms.
The three magnetograms are stacked along the channel dimension to form a 3-channel representation of shape $[3, 224, 224]$.
For the NP maps, regardless of type, every NP map is originally single-channel. 
We process each NP map by channel replication to obtain a three-channel representation of shape $[3, 224, 224]$.
When fed into the MVIT model, the sequences of both SHARP magnetograms and four types of NP maps are formatted as $[B, 3, T, 224, 224]$, where $B$ is the batch size and $T=16$ represents the time steps.

\begin{figure}[ht!]
	\centering
	\includegraphics[width=0.8\linewidth]{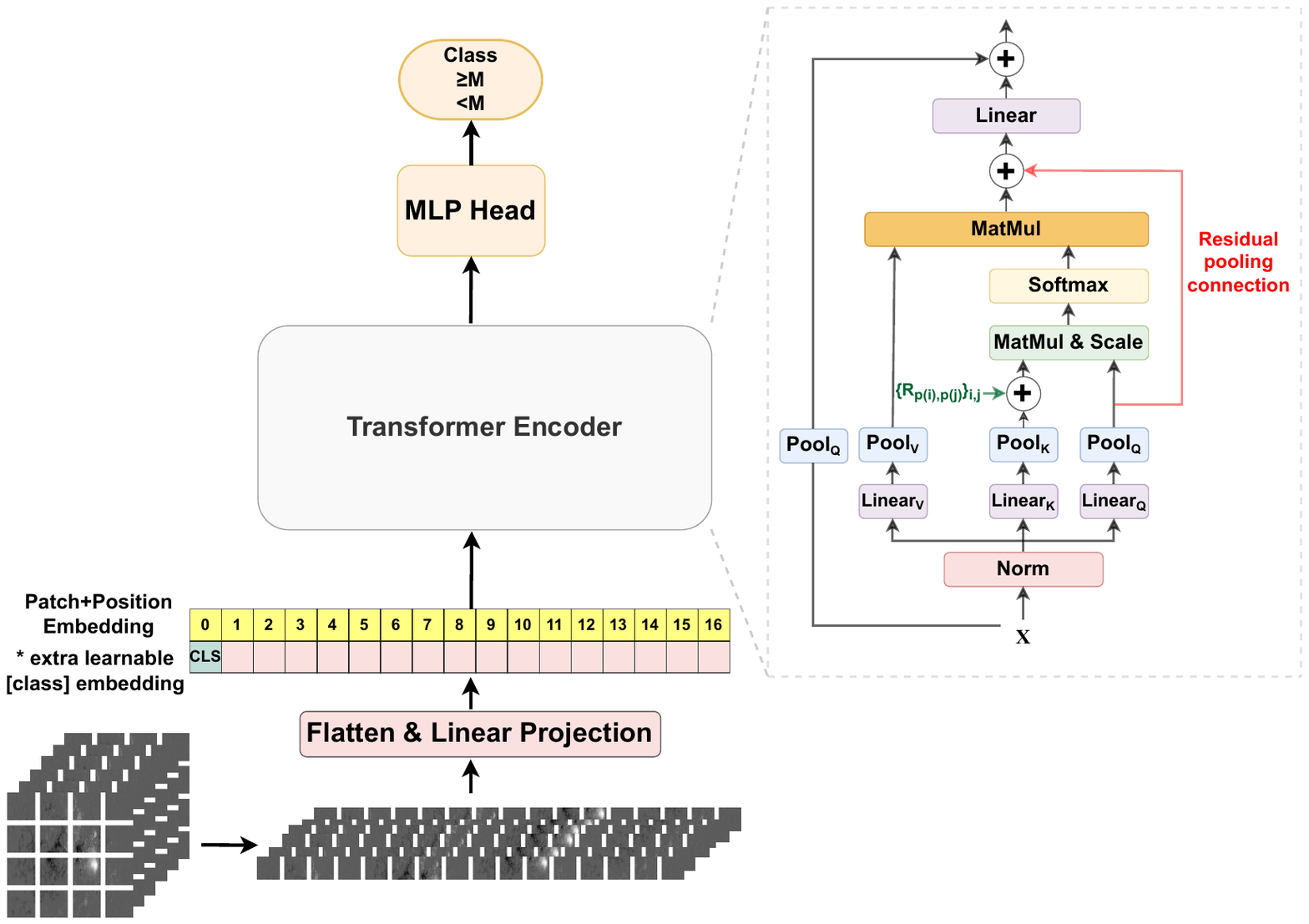} %
	\caption{The architecture of the MViT model for the first five experimental setups}
	\label{fig:MViT}
\end{figure}

During feature extraction, each 16-frame input sequence, whether a SHARP magnetogram or a single-type NP map sequence, is independently fed into the MViT backbone.
Figure~\ref{fig:MViT} illustrates the detailed architecture of the MViT backbone, which consists of a spatiotemporal patch and position embedding layer and multi-scale Transformer encoder blocks.
The input sequence is partitioned into spatiotemporal patches and linearly projected into patch tokens, with relative positional encodings added to preserve spatiotemporal location information. 
The resulting tokens are then processed by multi-scale Transformer encoder blocks, where pooling attention progressively reduces the token sequence length while expanding feature dimensions to construct hierarchical spatiotemporal representations.
Within these encoder blocks, residual connections are employed to alleviate information loss during the scaling process and preserve critical spatiotemporal information associated with solar flares.
The resulting hierarchical multi-scale representations enable the model to capture both local spatiotemporal patterns and global dependencies across different scales.
After the final encoder layer, the class token is extracted as the global representation for classification.

\begin{figure}[ht!]
	\centering
	\includegraphics[width=0.8\linewidth]{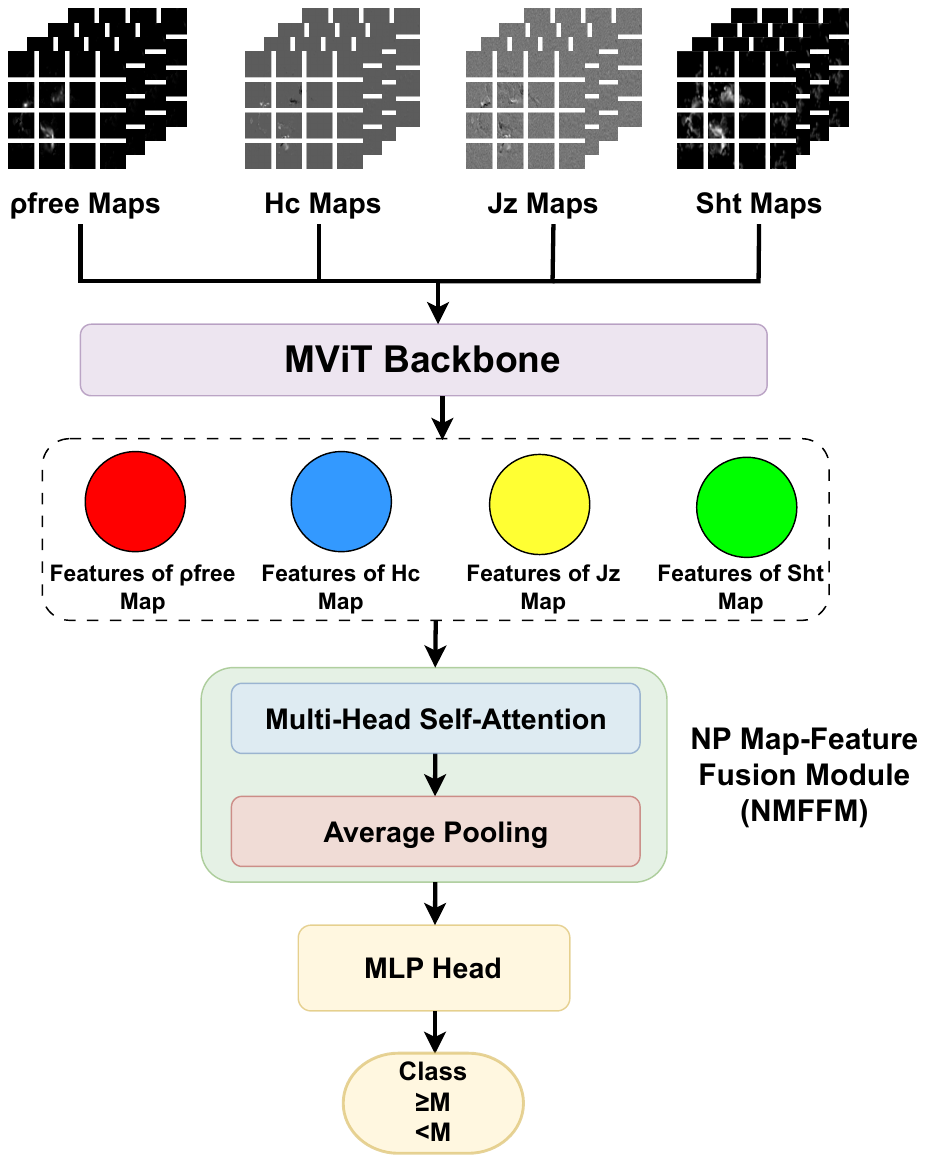} %
	\caption{The architecture of the MViT model for the sixth experimental setup.}
	\label{fig:MViT-NMFFM}
\end{figure}

We design six experimental setups based on different kinds of data inputs.
The first five setups are based on SHARP magnetograms, $\rho_{\mathrm{free}}$ maps, Sht maps, Jz maps, and Hc maps, respectively.
The sixth setup is based on the four types of NP maps.
For each of the first five independent experimental setups, the class token extracted from the corresponding input sequence is fed to the final MLP head, which is modified to have two output units for binary solar flare prediction.
The MLP head outputs the predicted probabilities of the AR producing a $<$ M-class and a $\ge$ M-class flare.
The architecture of the MViT model for the first five experimental setups is shown in Figure~\ref{fig:MViT}.
For the sixth setup, the MViT model incorporates a NP Map-Feature Fusion Module (NMFFM) to integrate features extracted from the four types of NP maps, while maintaining the original MViT backbone and the modified MLP head.
The NMFFM consists of a multi-head self-attention layer and an average pooling layer.
Figure~\ref{fig:MViT-NMFFM} presents the architecture of the MViT model for the sixth setup.
The input sequences of the four types of NP maps are fed into a weight-sharing MViT backbone to extract their corresponding class tokens.
Subsequently, these four class tokens are stacked along the map-type dimension to form a feature representation sequence of shape $[B, 4, d]$, where $4$ represents the number of NP map types and $d$ represents the feature dimension of the class token.  
This feature representation sequence is then fed into the NMFFM.
Within the NMFFM, the multi-head self-attention layer is first used to capture the dependencies among features from different types of NP maps.
The output of this multi-head self-attention layer is then aggregated via average pooling to obtain a joint feature representation of the four types of NP maps.
Finally, this joint feature representation is fed into the MLP head to obtain the predicted probabilities.

\subsection{Multimodal Fusion Prediction Model Based on HED Parameters and NP Maps} \label{subsec:多模态融合预测}

\begin{figure}[ht!]
	\centering
	\includegraphics[width=0.8\linewidth]{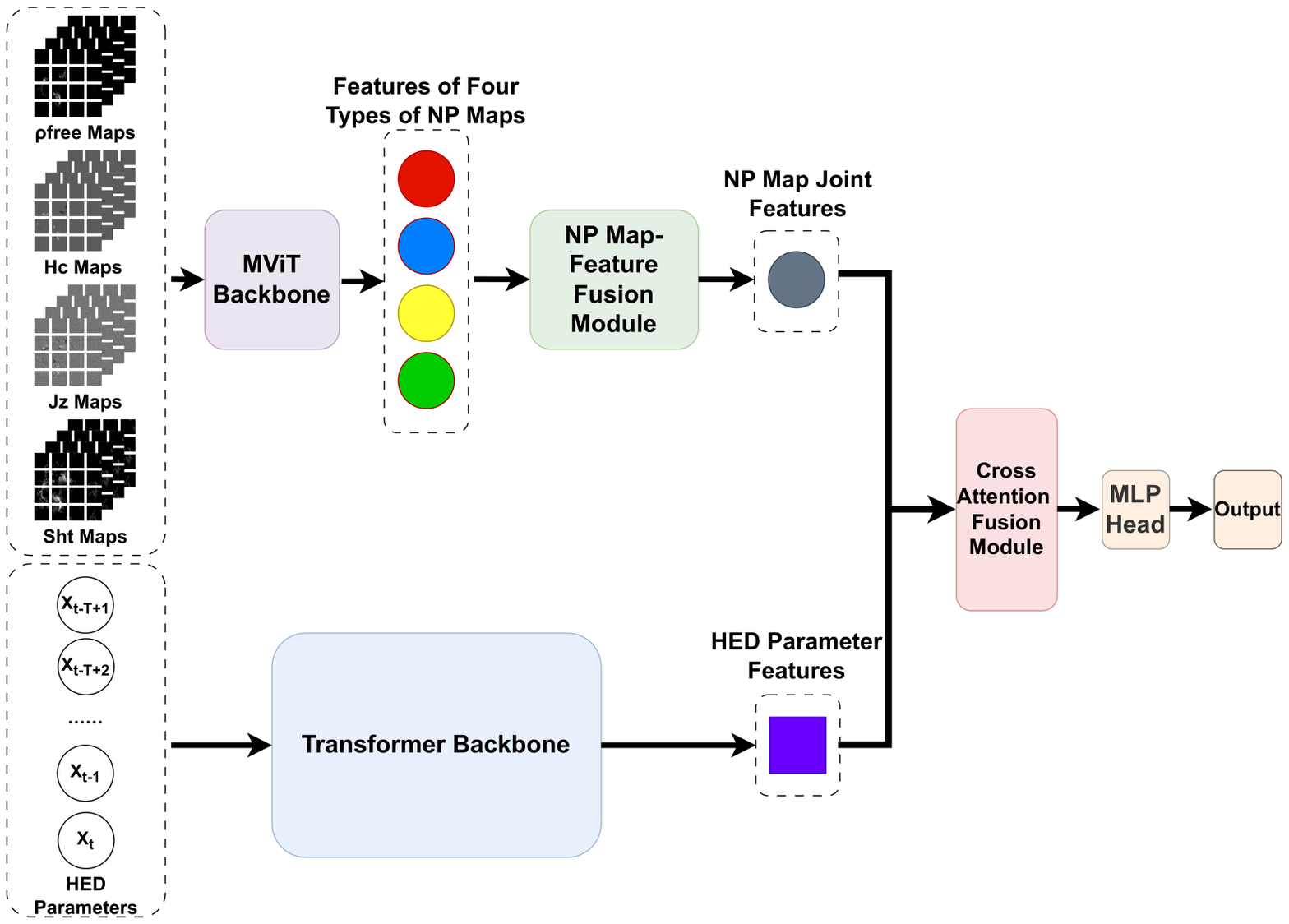} %
	\caption{The architecture of the cross-attention fusion model.}
	\label{fig:Cross Attention}
\end{figure}

We develop a cross-attention fusion model and a probability-weighted fusion model for solar flare prediction.
The inputs to both fusion models are HED parameters and four types of NP maps.
The cross-attention fusion model is built upon the Transformer and MViT architectures introduced in Sections \ref{subsec:Transformer} and \ref{subsec:MViT}, whereas the probability-weighted fusion model employs the Transformer model using HED parameter and the MViT model using four types of NP maps as ensemble members.
Figure~\ref{fig:Cross Attention} illustrates the architecture of the cross-attention fusion model.
The cross-attention fusion model adopts a dual-branch architecture to extract temporal features from HED parameters and joint features from four types of NP maps.
The sequence of HED parameters is first transformed into high-dimensional vector representations. 
The Transformer backbone subsequently models these sequences to extract the corresponding temporal features.
The sequences of four types of NP maps are fed into a weight-sharing MViT backbone to extract their corresponding class tokens. 
Then, a joint feature representation of the four extracted class tokens is generated through the NMFFM.
The temporal features from HED parameters and the joint features from four types of NP maps are then fused through a cross-attention module.
\citet{Zhao_2025} employed a cross-attention mechanism for the F10.7 index prediction to model the dependencies between the F10.7 index and solar images.
Similarly, we introduce a cross-attention module to fuse the temporal features from HED parameters with the joint features from four types of NP maps.
The joint features extracted from four types of NP maps serve as the query ($Q$), while the temporal features derived from HED parameters serve as the key ($K$) and value ($V$).
The computation process is expressed as:
\begin{equation}
	Q = F_{\mathrm{map}} W_Q,\quad
	K = F_{\mathrm{param}} W_K,\quad
	V = F_{\mathrm{param}} W_V,
\end{equation}
where $F_{\mathrm{map}}$ represents the joint features from four types of NP maps, 
$F_{\mathrm{param}}$ represents the temporal features from HED parameters, and $W_Q$, $W_K$, and $W_V$ are learnable linear projection matrices.
Subsequently, $Q$, $K$, and $V$ are linearly projected and then reshaped into $H$ attention heads.
The computation for the $i$-th attention head is as follows:
\begin{equation}
	\mathrm{head}_i = \mathrm{Softmax}\left(\frac{Q_i K_i^T}{\sqrt{d_h}}\right)V_i,
\end{equation}
where $d_h$ denotes the dimensionality of each attention head.
The output of the multi-head attention is expressed as:
\begin{equation}
	\mathrm{MultiHead}(Q,K,V) = \mathrm{Concat}(\mathrm{head}_1,\dots,\mathrm{head}_H)W_O,
\end{equation}
where $H$ is the number of attention heads and $W_O$ is the output linear projection matrix.
Finally, the output representation is fed into an MLP classifier to obtain the predicted probabilities.

\begin{figure}[ht!]
	\centering
	\includegraphics[width=0.8\linewidth]{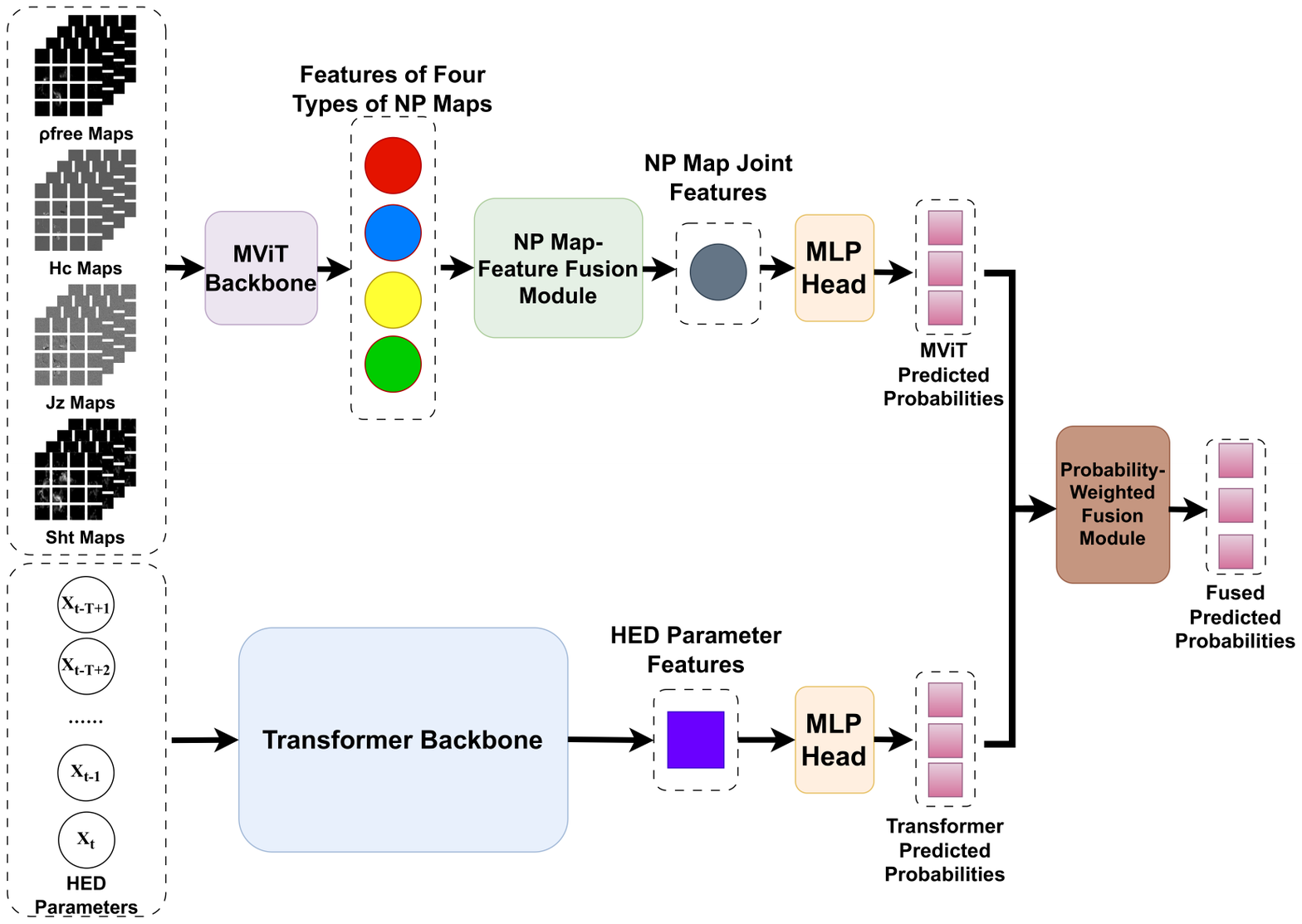} %
	\caption{The architecture of the probability-weighted fusion model.}
	\label{fig:Probability weighted fusion}
\end{figure}

The probability-weighted fusion model comprises two ensemble members, namely a Transformer model using HED parameters and an MViT model using four types of NP maps.
Figure~\ref{fig:Probability weighted fusion} illustrates the architecture of the probability-weighted fusion model.
This fusion model integrates the prediction probabilities from the two member models through the probability‑weighted fusion module to obtain the final prediction result \citep{Guerra2015,Guerra2020,Pandey2022}. 
The probability‑weighted fusion module employs a linear weighting strategy.
Specifically, the fused prediction probability is expressed as:
\begin{equation}
	p_{\rm fused} = w_{\rm map}\, p_{\rm map} + w_{\rm param}\, p_{\rm param},
\end{equation}
where $p_{\rm map}$ denotes the prediction probability produced by the MViT model using four types of NP maps, 
$p_{\rm param}$ denotes the prediction probability produced by the Transformer model using HED parameters.
Here, $w_{\rm map}$ and $w_{\rm param}$ represent the corresponding fusion weights.
The weights satisfy $w_{\rm map}+w_{\rm param}=1$, and both $w_{\rm map}$ and $w_{\rm param}$ are non-negative.
To determine the optimal fusion weight set, we perform a grid search over $w_{\rm param} \in [0,1]$ on the validation set, with $w_{\rm map} = 1 - w_{\rm param}$ and a step size of 0.001.
For each set of weights, the evaluation metrics for both categorical and probabilistic predictions are computed on the validation sets across the 10 CV data sets.
The two sets of fusion weights achieving the best categorical and probabilistic prediction performance, respectively, are selected as the optimal weight sets.
Subsequently, the two sets of optimal weights are applied to the testing sets across the 10 CV data sets, yielding the final results of categorical and probabilistic prediction.

\subsection{Model Training Setup and Optimization Strategies} \label{subsec:模型训练设置和优化策略}

To evaluate the predictive performance of models using different input data, we use the 10 CV data sets from the four kinds of data sets for training, validation, and testing.
Table~\ref{tab:training_params} lists the training hyperparameters for models using different input data.
The probability-weighted fusion model produces the final prediction by combining the output probabilities of the two member models, without requiring additional training.
During model training, all models use the Adam optimizer \citep{Kingma2014AdamAM} to minimize the cross-entropy loss function.
To mitigate the impact of class imbalance between positive and negative samples in the data set, we adopt a weighted cross-entropy (WCE) function as the loss function, which is formulated as follows:
\begin{equation}
	\mathrm{loss} = \sum_{i=1}^{B} \sum_{c=0}^{C-1} \omega_c \, y_{ic} \, \log(\hat{y}_{ic}),
\end{equation}
\begin{equation}
	\omega_c = \frac{N_{\rm total}}{C \cdot N_c},
\end{equation}
where $B$ denotes the number of samples in each training batch, and $C$ represents the number of classes.
$y_{ic}$ and $\hat{y}_{ic}$ denote the target label and predicted probability of the $i$-th sample for class $c$, respectively.
$\omega_c$ is the weight assigned to class $c$ to reweight the contribution of class $c$ to the total loss.
$N_{\rm total}$ represents the total number of training samples, while $N_c$ represents the number of samples belonging to class $c$.
The Transformer model is trained from scratch. 
For the MViT model, we initialize it with pretrained MViT-Small weights trained on Kinetics-400.
The 'Small' refers to a light-weight configuration with reduced model parameters and computational complexity.

\begin{deluxetable}{lccccccc}[ht!]
	\tabletypesize{\footnotesize}
	\tablewidth{0pt}
	\tablecaption{Optimal Training Hyperparameters for the Models \label{tab:training_params}}
	\tablehead{
		\colhead{Model} & \colhead{Input Size} & \colhead{Batch Size} & \colhead{Learning Rate} & \colhead{Epoch} & \colhead{Optimizer	} & \colhead{Loss Function}
	}
	\startdata
	Transformer(HED Parameters) & $[ 40, 6]$ & 10 & $1.55\mathrm{e}{-4}$ & 150 & Adam & weighted cross-entropy \\
	Transformer(SHARP Parameters) & $[40, 10]$ & 10 & $7.50\mathrm{e}{-5}$ & 150 & Adam & weighted cross-entropy \\
	MViT(Single-Type NP Map) & $[ 3, 16, 224, 224]$ & 4 & $1.02\mathrm{e}{-5}$ & 30 & Adam & weighted cross-entropy \\
	MViT(Four-Type NP Maps) & $[4, 3, 16, 224, 224]$ & 4 & $1.02\mathrm{e}{-5}$ & 30 & Adam & weighted cross-entropy \\
	MViT(SHARP Magnetograms) & $[ 3, 16, 224, 224]$ & 4 & $1.02\mathrm{e}{-5}$ & 30 & Adam & weighted cross-entropy \\
	Cross-Attention Fusion Model & $([40,6], [4,3,16,224,224])$ & 4 & $1.02\mathrm{e}{-5}$ & 30 & Adam & weighted cross-entropy \\
	\enddata
\end{deluxetable}

\section{Results} \label{sec: Results}

We formulate solar flare prediction as a binary classification task and evaluate model performance in both categorical and probabilistic prediction.
The categorical performance is evaluated using the confusion matrix.
Specifically, samples correctly predicted as positive are defined as true positives (TP), those correctly predicted as negative are defined as true negatives (TN), those incorrectly predicted as positive are defined as false positives (FP), and those incorrectly predicted as negative are defined as false negatives (FN).
Table~\ref{tab:categorical_scores} presents several commonly used metrics derived from the four confusion matrix components, including precision, recall, accuracy, false alarm ratio (FAR), false positive rate (FPR), Heidke skill score (HSS), and true skill statistic (TSS).
Since most categorical metrics are sensitive to class imbalance, whereas the TSS is relatively robust to class imbalance \citep{Bloomfield_2012,Bobra2015}.
We adopt TSS as the primary metric for categorical prediction performance. The remaining metrics serve as supplementary references.

To evaluate the probabilistic prediction performance, we adopt the Brier Skill Score (BSS; \citeauthor{Wilks2010}, \citeyear{Wilks2010}) as the evaluation metric.
BSS is derived from the Brier Score (BS; \citeauthor{Brier1950}, \citeyear{Brier1950}), and Table~\ref{tab:prob_scores} presents the formulas for both BS and BSS.
Here, $N$ is the total number of samples in the testing set.
$y_i$ represents the target label of the $i$-th sample, where $y_i=1$ indicates a $\ge$M-class flare event and $y_i=0$ indicates a $<$M-class flare event.
$\hat{y}_i$ represents the predicted probability of a $\ge$M-class flare for the $i$-th sample, and $\bar{y}$ indicates the mean occurrence rate of $\ge$M-class flare events in the testing set.

\begin{deluxetable}{lccc}
	\tablecaption{Categorical Prediction Evaluation Metrics Computed from the Confusion Matrix \label{tab:categorical_scores}}
	\tablehead{
		\colhead{Metric} & \colhead{Formula} & \colhead{Range} & \colhead{Perfect}
	}
	\startdata
	Precision & $\frac{{\rm TP}}{{\rm TP}+{\rm FP}}$ & $0 \sim 1$ & 1 \\
	Recall & $\frac{{\rm TP}}{{\rm TP}+{\rm FN}}$ & $0 \sim 1$ & 1 \\
	Accuracy & $\frac{{\rm TP}+{\rm TN}}{{\rm TP}+{\rm FP}+{\rm TN}+{\rm FN}}$ & $0 \sim 1$ & 1 \\
	FAR & $\frac{{\rm FP}}{{\rm TP}+{\rm FP}}$ & $0 \sim 1$ & 0 \\
	FPR & $\frac{{\rm FP}}{{\rm FP}+{\rm TN}}$ & $0 \sim 1$ & 0 \\
	HSS & $\frac{2[({\rm TP} \times {\rm TN}) - ({\rm FN} \times {\rm FP})]}{({\rm TP}+{\rm FN})({\rm FN}+{\rm TN}) + ({\rm TP}+{\rm FP})({\rm FP}+{\rm TN})}$ & $-\infty \sim 1$ & 1 \\
	TSS & $\frac{{\rm TP}}{{\rm TP}+{\rm FN}} - \frac{{\rm FP}}{{\rm FP}+{\rm TN}}$ & $-1 \sim 1$ & 1 \\
	\enddata
\end{deluxetable}

\begin{deluxetable}{lccc}
	\tablecaption{Probabilistic Prediction Evaluation Metrics \label{tab:prob_scores}}
	\tablehead{
		\colhead{Metric} & \colhead{Formula} & \colhead{Range} & \colhead{Perfect}
	}
	\startdata
	BS & $ \frac{1}{N} \sum_{i=1}^{N}(y_i - \hat{y}_i)^2$ & $0 \sim 1$ & 0 \\
	BSS & $ 1 - \frac{\mathrm{BS}}{\frac{1}{N}\sum_{i=1}^{N}(y_i - \bar{y})^2}$ & $-\infty \sim 1$ & 1 \\
	\enddata
\end{deluxetable}

\subsection{Prediction Performance of the Models Using NP Maps and SHARP Magnetograms} \label{subsec:HED图像与SHARP磁图的预测性能比较}

In this study, the MViT model undergoes training, validation, and testing on the NP	map data set and the SHARP magnetogram data set.
During training for categorical prediction, the TSS on the validation set is monitored at each epoch, and the model with the best validation TSS is saved.
Similarly, during training for probabilistic prediction, we monitor the BSS on the validation set at each epoch and save the model with the best validation BSS.
The saved models are then evaluated on the testing set to obtain the categorical and probabilistic prediction results.
For the 10 CV data sets, the above process is repeated on their respective training, validation, and testing sets. 
The mean and standard deviation of the categorical and probabilistic prediction results are then reported.
For categorical prediction, the classification threshold is set to 0.5. 
Samples are classified as positive if the predicted probability is greater than or equal to 0.5, and negative otherwise.

Table~\ref{tab:TSS of image} and~\ref{tab:BSS of image} present the categorical and probabilistic prediction results of the MViT model for $\ge$M-class solar flares within 24 hr, using NP maps and SHARP magnetograms as inputs.
The best value in each column is highlighted in bold.
As shown in Tables~\ref{tab:TSS of image} and~\ref{tab:BSS of image}, the model using SHARP magnetograms achieves a TSS of $0.317 \pm 0.104$ and a BSS of $0.114 \pm 0.073$.
The MViT models, each using a single type of NP map as input, achieve TSS values ranging from 0.492 to 0.637 and BSS values ranging from 0.278 to 0.464.
In categorical prediction, the model using $\rho_{\mathrm{free}}$ maps performs the best, reaching a TSS of $0.637 \pm 0.052$.
The models using Jz and Sht maps achieve performance comparable to that of the model using $\rho_{\mathrm{free}}$ maps, with TSS values of $0.632 \pm 0.054$ and $0.600 \pm 0.088$, respectively.
The model using Hc maps attains a relatively low TSS of $0.492 \pm 0.079$, but still outperforms the model using SHARP magnetograms.
In probabilistic prediction, the model using $\rho_{\mathrm{free}}$ maps achieves the highest BSS of $0.464 \pm 0.067$.
The models using Jz and Sht maps yield BSS values of $0.439 \pm 0.048$ and $0.396 \pm 0.098$, respectively.
Although the model using Hc maps yields a modest BSS of $0.278 \pm 0.111$, it remains superior to the model using SHARP magnetograms.
The results indicate that the MViT models, each using a single type of NP map as input, achieve better performance in both categorical and probabilistic predictions than the model using SHARP magnetograms.

In addition, Tables~\ref{tab:TSS of image} and~\ref{tab:BSS of image} present the categorical and probabilistic prediction results of the MViT model for $\ge$M-class solar flares within 24 hr, using four types of NP maps as input.
In categorical prediction, the model using four types of NP maps achieves a TSS of $0.646 \pm 0.081$.
Compared with the models using $\rho_{\mathrm{free}}$ and Jz maps, the model using four types of NP maps achieves a comparable TSS value.
In probabilistic prediction, the model using four types of NP maps attains a BSS of $0.506 \pm 0.084$. 
This model slightly outperforms the MViT models, each of which uses a single type of NP map as input.
The results demonstrate that the model using four types of NP maps performs comparably to or outperforms the models using a single type of NP map in both categorical and probabilistic prediction.
Based on this finding, we use the four types of NP maps as inputs for the multimodal fusion models described in Section~\ref{subsec:多模态融合预测性能}.

\begin{deluxetable}{l c c c c c c c}
	\tablecolumns{8}  
	\tablecaption{The Categorical Prediction Results of MViT for $\ge$M-Class Flares within 24 hr Using NP Maps and SHARP Magnetograms \label{tab:TSS of image}}
	\tabletypesize{\scriptsize}
	\tablewidth{0pt}  
	\tablehead{
		\colhead{\multirow{2}{*}{Data}} & \multicolumn{7}{c}{Metric} \\ 
		\cline{2-8} 
		& \colhead{Accuracy} & \colhead{Precision} & \colhead{Recall} & \colhead{FAR} & \colhead{FPR} & \colhead{TSS} & \colhead{HSS}
	}
	\startdata
	$\rho_{\mathrm{free}}$ Map      & 0.818$\pm$0.031 & 0.775$\pm$0.074 & \textbf{0.817$\pm$0.071} & 0.224$\pm$0.074 & 0.181$\pm$0.083 & 0.637$\pm$0.052 & 0.631$\pm$0.058 \\
	Hc Map         & 0.750$\pm$0.040 & 0.703$\pm$0.073 & 0.722$\pm$0.109 & 0.296$\pm$0.073 & 0.246$\pm$0.111 & 0.492$\pm$0.079 & 0.489$\pm$0.079 \\
	Jz Map          & 0.820$\pm$0.027 & 0.791$\pm$0.060 & 0.789$\pm$0.086 & 0.208$\pm$0.060 & 0.157$\pm$0.086 & 0.632$\pm$0.054 & 0.632$\pm$0.054 \\
	Sht Map         & 0.808$\pm$0.040 & 0.787$\pm$0.067 & 0.752$\pm$0.098 & 0.212$\pm$0.067 & 0.165$\pm$0.077 & 0.600$\pm$0.088 & 0.603$\pm$0.085 \\
	Four-Type NP Maps & \textbf{0.827$\pm$0.035} & \textbf{0.792$\pm$0.055} & 0.800$\pm$0.092 & \textbf{0.207$\pm$0.055} & \textbf{0.154$\pm$0.058} & \textbf{0.646$\pm$0.081} & \textbf{0.644$\pm$0.076} \\
	SHARP Magnetograms & 0.664$\pm$0.056 & 0.609$\pm$0.089 & 0.622$\pm$0.113 & 0.390$\pm$0.089 & 0.305$\pm$0.126 & 0.317$\pm$0.104 & 0.315$\pm$0.105 \\
	\enddata
	\tablecomments{The best value in each column is highlighted in bold.}
\end{deluxetable}

Overall, the models using NP maps consistently outperform those using SHARP magnetograms.
This advantage arises because NP maps manifest the magnetic field non-potentiality of ARs, which are thought to be closely related to the occurrence of solar flares\citep{WangJX1996,Sadykov_2017,Vasantharaju_2018}.
\citet{LiTing_2024} found that large flares tend to occur in ARs with large amount of the total photospheric free energy density and large average shear angle. 
Large flares usually occur at ARs with strong electric currents and current helicity near strong and highly sheared PILs, which implies the existence of flux ropes
\citep{Toriumi_2019,Liu2020RAA}.
Flare prediction models using NP maps may more effectively
capture the spatial structures of core regions that are critical to flare initiation.

\begin{deluxetable}{l c c}
	\tablecaption{The Probabilistic Prediction Results of MViT for $\ge$M-Class Flares within 24 hr Using NP Maps and SHARP Magnetograms \label{tab:BSS of image}}
	\tabletypesize{\scriptsize}
	\tablewidth{0pt}
	\tablehead{
		\colhead{\multirow{2}{*}{\makecell[c]{Data}}} & \multicolumn{2}{c}{Metric} \\
		\cline{2-3}
		& \colhead{BS} & \colhead{BSS}
	}
	\startdata
	$\rho_{\mathrm{free}}$ Map        & 0.130$\pm$0.016 & 0.464$\pm$0.067 \\
	Hc Map          & 0.175$\pm$0.027 & 0.278$\pm$0.111 \\
	Jz Map          & 0.136$\pm$0.011 & 0.439$\pm$0.048 \\
	Sht Map          & 0.146$\pm$0.023 & 0.396$\pm$0.098 \\
	Four-Type NP Maps & \textbf{0.119$\pm$0.020} & \textbf{0.506$\pm$0.084} \\
	SHARP Magnetograms & 0.215$\pm$0.017 & 0.114$\pm$0.073 \\
	\enddata
	\tablecomments{The best value in each column is highlighted in bold.}
\end{deluxetable}

\subsection{Prediction Performance of the Models Using HED Parameters and SHARP Parameters} \label{subsec:HED参数与SHARP参数数据的预测性能比较以及与图像的性能对比}

In this subsection, the Transformer model undergoes training, validation, and testing on the HED parameter data set and the SHARP parameter data set.
Table~\ref{tab:TSS of params} and~\ref{tab:BSS of params} present the categorical and probabilistic prediction results of the Transformer model for $\ge$M-class flares within 24 hr using HED parameters and SHARP parameters.
In Table~\ref{tab:TSS of params}, the categorical prediction results are computed using a probability threshold of 0.5.
In categorical prediction, the model using HED parameters achieves a TSS of $0.730\pm0.049$, which is notably higher than that of $0.503\pm0.060$ for the model using SHARP parameters.
Moreover, in probabilistic prediction, the BSS of the model using HED parameters is $0.591\pm0.037$, substantially higher than the $0.248\pm0.040$ of the model using SHARP parameters.
Overall, the model using HED parameters outperforms the model using SHARP parameters in both categorical and probabilistic predictions.
Accordingly, the HED parameters are used as inputs to the multimodal fusion model introduced in Section~\ref{subsec:多模态融合预测性能}.

In addition, we compare the prediction performance of models using HED parameters, SHARP parameters, NP maps, and SHARP magnetograms.
Based on the comparison results presented in Section~\ref{subsec:HED图像与SHARP磁图的预测性能比较}, the model based on NP maps mentioned here is the one utilizing four types of NP maps.
As shown in Tables~\ref{tab:TSS of params} and~\ref{tab:BSS of params}, in categorical prediction, the model using HED parameters achieves the highest TSS of $0.730\pm0.049$. 
The model using four types of NP maps ranks second, with a TSS of $0.646\pm0.081$.
Both aforementioned models outperform the models using SHARP parameters and SHARP magnetograms, which obtain lower TSS values of $0.503\pm0.060$ and $0.317\pm0.104$, respectively.
In probabilistic prediction, the model using HED parameters achieves a BSS of $0.591\pm0.037$.
In contrast, the BSS of the model using four types of NP maps is $0.506 \pm 0.084$.
Both models substantially outperform the model using SHARP parameters and the model using SHARP magnetograms, which obtain BSS values of $0.248\pm0.040$ and $0.114 \pm 0.073$, respectively.
The results indicate that the models using HED parameters and those using NP maps both achieve better performance than those using SHARP parameters and those using SHARP magnetograms.
Furthermore, models using HED parameters and SHARP parameters outperform those using NP maps and SHARP magnetograms, respectively.

\begin{deluxetable}{l c c c c c c c}
	\tablecolumns{8}
	\tablecaption{The Categorical Prediction Results of Models for $\ge$M-Class Flares within 24 hr Using HED Parameters, SHARP Parameters, Four Types of NP Maps, and SHARP Magnetograms  \label{tab:TSS of params}}
	\tabletypesize{\scriptsize}
	\setlength{\tabcolsep}{3pt}
	\tablewidth{\textwidth}  
	\tablehead{
		\colhead{\multirow{2}{*}{Model}} & \multicolumn{7}{c}{Metric} \\ 
		\cline{2-8} 
		& \colhead{Accuracy} & \colhead{Precision} & \colhead{Recall} & \colhead{FAR} & \colhead{FPR} & \colhead{TSS} & \colhead{HSS}
	}
	\startdata
	Transformer(HED Parameters)   & \textbf{0.866$\pm$0.022} & \textbf{0.832$\pm$0.045} & \textbf{0.857$\pm$0.066} & \textbf{0.167$\pm$0.045} & \textbf{0.126$\pm$0.051} & \textbf{0.730$\pm$0.049} & \textbf{0.726$\pm$0.046} \\
	Transformer(SHARP Parameters) & 0.750$\pm$0.032 & 0.686$\pm$0.055 & 0.760$\pm$0.085 & 0.313$\pm$0.055 & 0.257$\pm$0.080 & 0.503$\pm$0.060 & 0.495$\pm$0.060 \\
	MViT(Four-Type NP Maps) & 0.827$\pm$0.035 & 0.792$\pm$0.055 & 0.800$\pm$0.092 & 0.207$\pm$0.055 & 0.154$\pm$0.058 & 0.646$\pm$0.081 & 0.644$\pm$0.076 \\
	MViT(SHARP Magnetograms) & 0.664$\pm$0.056 & 0.609$\pm$0.089 & 0.622$\pm$0.113 & 0.390$\pm$0.089 & 0.305$\pm$0.126 & 0.317$\pm$0.104 & 0.315$\pm$0.105 \\
	\enddata
	\tablecomments{The best value in each column is highlighted in bold.}
\end{deluxetable}

Previously, \citet{Li_2025_MultipleDataProducts} compared the prediction performance of models based on knowledge-informed features (e.g., R\_VALUE, AREA\_ACR) and SHARP LOS magnetograms.
The results showed that the models using knowledge-informed features outperformed those using LOS magnetograms.
In our work, the performance comparison between the model using SHARP parameters and the model using SHARP magnetograms reveals a similar trend.
We further compare the performance of the model using HED parameters and the model using four types of NP maps, and the former outperforms the latter.
Furthermore, the data used by \citet{Li_2025_MultipleDataProducts} are all derived from SHARP LOS magnetograms, whereas the HED parameters, NP maps, SHARP parameters, and SHARP magnetograms used in this study are derived from SHARP vector magnetograms.
\citet{Li_2024} compared the performance of models based on HED parameters and SHARP parameters.
They found that the models using HED parameters outperformed those using SHARP parameters.
We obtain the same conclusion in the comparison of model performance.
Different from the previous study, we further introduce NP maps and SHARP vector magnetograms as inputs to the solar flare prediction model.
We compare the performance of models based on HED parameters, NP maps, SHARP parameters, and SHARP magnetograms to evaluate the effectiveness of different data inputs for flare prediction.
Ultimately, we find that the models using HED parameters and those using NP maps both outperform those using SHARP parameters and those using SHARP magnetograms.

\begin{deluxetable}{l c c}
	\tablecaption{The Probabilistic Prediction Results of Models for $\ge$M-Class Flares within 24 hr Using HED Parameters, SHARP Parameters, Four Types of NP Maps, and SHARP Magnetograms \label{tab:BSS of params}}
	\tabletypesize{\scriptsize}
	\tablewidth{0pt}
	\tablehead{
		\colhead{\multirow{2}{*}{\makecell[c]{Model}}} & \multicolumn{2}{c}{Metric} \\
		\cline{2-3}
		& \colhead{BS} & \colhead{BSS}
	}
	\startdata
	Transformer(HED Parameters)   & \textbf{0.099$\pm$0.009} & \textbf{0.591$\pm$0.037} \\
	Transformer(SHARP Parameters) & 0.183$\pm$0.009 & 0.248$\pm$0.040 \\
	MViT(Four-Type NP Maps) & 0.119$\pm$0.020 & 0.506$\pm$0.084 \\
	MViT(SHARP Magnetograms) & 0.215$\pm$0.017 & 0.114$\pm$0.073 \\
	\enddata
	\tablecomments{The best value in each column is highlighted in bold.}
\end{deluxetable}

\subsection{Prediction Performance of the Multimodal Fusion Models Using HED Parameters and NP Maps}\label{subsec:多模态融合预测性能}

In this subsection, we employ two multimodal fusion models, namely a cross-attention fusion model and a probability-weighted fusion model.
Both fusion models take HED parameters and four types of NP maps as inputs.
The cross-attention fusion model undergoes training, validation, and testing on the 10 CV data sets from the HED parameter data set and the NP map data set.
The probability-weighted fusion model, in contrast, combines the output probabilities of two member models through linear weighting to produce the final predictions.
Specifically, we use the trained Transformer model based on HED parameters and the trained MViT model based on four types of NP maps, both of which are employed in Sections~\ref{subsec:HED图像与SHARP磁图的预测性能比较} and~\ref{subsec:HED参数与SHARP参数数据的预测性能比较以及与图像的性能对比}, to produce predicted probabilities on the validation sets.
Then, the fusion weights are optimized on the validation sets, with TSS and BSS serving as the objective functions for categorical and probabilistic prediction, respectively.
The two sets of fusion weights that achieve the highest TSS and BSS on the validation sets are selected as the optimal weight sets. 
Finally, the optimal weight sets are applied to the testing sets to generate the final categorical and probabilistic prediction results.
The categorical prediction results are computed with a probability threshold of 0.5.
In this study, the optimal fusion weight sets $(w_{\mathrm{param}}, w_{\mathrm{map}})$ of the probability-weighted fusion model are $(0.743, 0.257)$ for categorical prediction and $(0.597, 0.403)$ for probabilistic prediction, respectively.

Table~\ref{tab:multi modal fusion TSS} and~\ref{tab:BSS of fusion} present the categorical and probabilistic prediction results of two fusion models for $\ge$M-class flares within 24 hr.
The Transformer model based on HED parameters and the MViT model based on four types of NP maps employed in Sections~\ref{subsec:HED图像与SHARP磁图的预测性能比较} and~\ref{subsec:HED参数与SHARP参数数据的预测性能比较以及与图像的性能对比} are included as the unimodal baseline models for comparison.
In categorical prediction, the probability-weighted fusion model achieves a TSS of $0.774\pm0.056$, outperforming both the Transformer model using HED parameters and the MViT model using four types of NP maps, with TSS scores of $0.730\pm0.049$ and $0.646\pm0.081$, respectively.
The cross-attention fusion model obtains a TSS of $0.711\pm0.065$, which is lower than the $0.730\pm0.049$ of the Transformer model using HED parameters, indicating that the introduction of the cross-attention mechanism does not further improve the categorical prediction performance. 
However, the cross-attention fusion model still outperforms the MViT model using four types of NP maps.
In probabilistic prediction, the probability-weighted fusion model achieves the highest BSS of $0.616\pm0.056$. It outperforms the Transformer model using HED parameters with a BSS of $0.591\pm0.037$ and the MViT model using four types of NP maps with a BSS of $0.506 \pm 0.084$.
The cross-attention fusion model yields a BSS of $0.581\pm0.087$, lower than the Transformer model using HED parameters but still higher than the MViT model using four types of NP maps.
We observe that the probability-weighted fusion model improves the prediction performance by combining the output probabilities of two member models. 
It outperforms both the Transformer model using HED parameters and the MViT model using four types of NP maps in categorical and probabilistic predictions.

\begin{figure}[htbp]
	\centering
	
	\begin{subfigure}[t]{0.48\textwidth}
		\centering
		\includegraphics[width=\textwidth]{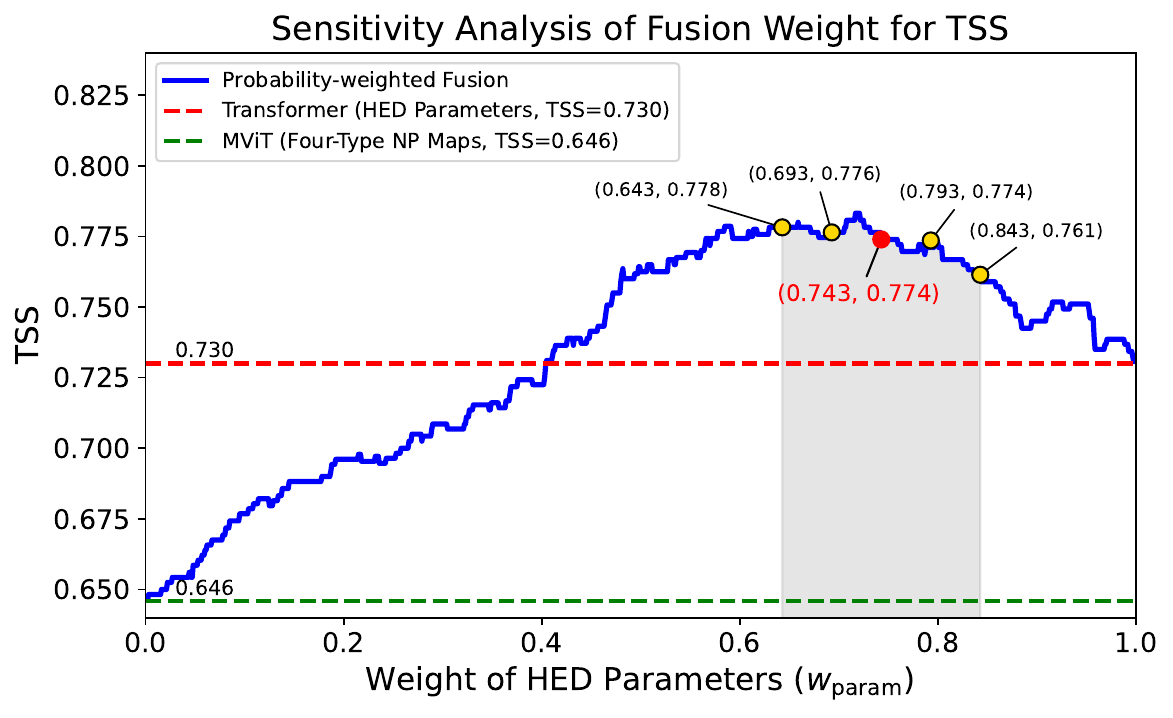}
		\caption{}  
	\end{subfigure}
	\hfill
	\begin{subfigure}[t]{0.48\textwidth}
		\centering
		\includegraphics[width=\textwidth]{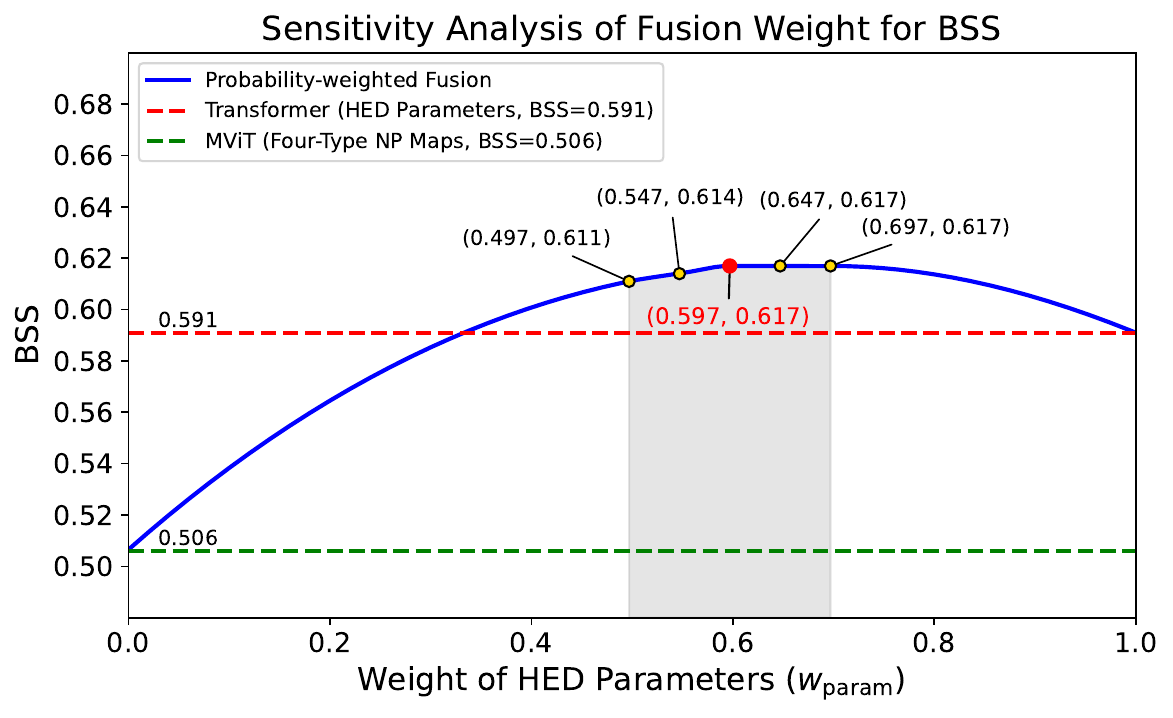}
		\caption{}  
	\end{subfigure}
	
	\caption{Sensitivity analysis of fusion weights for categorical and probabilistic predictions. Panel (a) shows the variation of TSS under perturbations of the optimal fusion weight, and panel (b) shows the corresponding results for BSS.}
	\label{fig:weight_sensitivity}
\end{figure}

To investigate the sensitivity of the performance of the probability-weighted fusion model to the fusion weights, we gradually perturb the optimal weights and evaluate the resulting variations in TSS and BSS on the testing sets.
Figure~\ref{fig:weight_sensitivity} presents the results of the sensitivity analysis.
In Figures~\ref{fig:weight_sensitivity} (a) and (b), the $x$-axis represents $w_{\mathrm{param}}$, while the $y$-axis represents TSS and BSS, respectively.
The gray-shaded region denotes the local analysis interval around the optimal weight.
As shown in Figure~\ref{fig:weight_sensitivity} (a), we conduct a sensitivity analysis for categorical prediction, centering on the optimal weight $w_{\mathrm{param}}=0.743$ obtained on the validation sets.
We first evaluate the variation in model performance within a narrow range of $\pm 0.05$ around the optimal weight.
When $w_{\mathrm{param}}$ lies within $[0.693,0.793]$, the TSS of the probability-weighted fusion model remains consistently around 0.774, indicating that the categorical prediction performance of the model is nearly insensitive to small weight perturbations.
We further expand the perturbation range around the optimal weight to $\pm 0.10$.
With $w_{\mathrm{param}}$ in $[0.643,0.843]$, the TSS varies only between 0.761 and 0.778, showing a relatively small overall fluctuation.
Even at the interval boundary, when $w_{\mathrm{param}}=0.843$, the TSS drops only slightly to 0.761.
Across the entire analysis interval, the TSS of the fusion model remains higher than the Transformer model using HED parameters at 0.730 and the MViT model using four types of NP maps at 0.646.

In probabilistic prediction, as shown in Figure~\ref{fig:weight_sensitivity} (b), we conduct the analysis centered on the optimal weight $w_{\mathrm{param}}=0.597$ obtained on the validation sets.
We first examine the variations in probabilistic prediction performance within a narrow range of $\pm 0.05$ around the optimal weight.
The BSS reaches its maximum of 0.617 at $w_{\mathrm{param}}=0.597$.
When $w_{\mathrm{param}}$ lies within $[0.547,0.647]$, the BSS of the fusion model remains consistently close to the maximum BSS value, demonstrating remarkable stability.
We further expand the perturbation range to $\pm 0.10$.
With $w_{\mathrm{param}}$ in $[0.497,0.697]$, the BSS varies only slightly between 0.611 and 0.617.
Across the entire analysis interval, the BSS of the probability-weighted fusion model remains higher than the Transformer model using HED parameters at 0.591 and the MViT model using four types of NP maps at 0.506.
Overall, the TSS and BSS of the probability-weighted fusion model show only mild fluctuations within a local perturbation range around the optimal weights in both categorical and probabilistic predictions. 
This suggests that the prediction performance of the fusion model is relatively insensitive to changes in the fusion weights, indicating strong stability.

We observe that the cross-attention fusion model does not outperform the Transformer model using HED parameters. 
Cross-modal interactions and complementary information between different modalities are crucial for multimodal tasks, but the heterogeneity of multimodal data makes it challenging to model such interactions \citep{JIAO20241}. 
In this study, the HED parameters and NP maps differ substantially in data representation, which may pose challenges for effective feature interaction modeling. 
Furthermore, \citet{LIHUI2024102147} note that commonly used cross-attention modules primarily focus on correlations, whereas fusion tasks require capturing complementary information. 
The cross-attention mechanism adopted in this study may not fully capture complementary information, which could limit further improvements in prediction performance.
The probability-weighted fusion model further improves the prediction performance by combining the output probabilities of the Transformer model using HED parameters and the MViT model using four types of NP maps.
This improvement may be attributable to two main factors.
On the one hand, this method performs fusion at the decision level. Decision-level fusion can, to some extent, circumvent the difficulties arising from modeling cross-modal feature interactions.
On the other hand, both the Transformer model using HED parameters and the MViT model using four types of NP maps possess strong individual predictive capabilities. 
The linear weighting of predicted probabilities integrates the outputs of both models while preserving their respective advantages, and may further improve performance by exploiting the complementarity between their probabilistic predictions.

There are other types of loss functions capable of addressing the class imbalance problem, commonly including Focal Loss (FL; \citeauthor{Lin_2017_ICCV_focalloss} \citeyear{Lin_2017_ICCV_focalloss}) and Class-Balanced Loss (CBL; \citeauthor{Cui_2019_CVPR_CB} \citeyear{Cui_2019_CVPR_CB}).
We conduct additional comparative experiments using FL and CBL.
Specifically, four selected models are considered in these experiments.
The Transformer using HED parameters, the MViT using four types of NP maps, and the cross-attention fusion model are each trained using FL and CBL.
For the probability-weighted fusion model, we use the output probabilities of the corresponding Transformer and MViT models trained with FL or CBL to obtain the final predictions.
We then compare the categorical prediction performance of these models with that of the corresponding models using WCE.
The detailed results are presented in Table~\ref{tab:loss_comparison} in the Appendix.
Overall, the models using FL and CBL achieve categorical prediction performance comparable to that of the models using WCE, with no clear improvement. 
Accordingly, we adopt WCE as the loss function in this study.

\begin{deluxetable*}{l c c c c c c c}
	\tablecolumns{8}  
	\tablecaption{Comparison of Categorical Prediction Performance between Multimodal Fusion Models Using HED Parameters and NP Maps and Baseline Models
		\label{tab:multi modal fusion TSS}}
	\tabletypesize{\scriptsize}  
	\tabcolsep=1.5pt  
	\tablewidth{\textwidth}  
	\tablehead{
		\colhead{\multirow{2}{*}{Model}} & \multicolumn{7}{c}{Metric} \\ 
		\cline{2-8} 
		& \colhead{Accuracy} & \colhead{Precision} & \colhead{Recall} & \colhead{FAR} & \colhead{FPR} & \colhead{TSS} & \colhead{HSS}
	}
	\startdata
	Cross-Attention Fusion Model & 0.862$\pm$0.029 & 0.857$\pm$0.061 & 0.812$\pm$0.080 & 0.142$\pm$0.061 & 0.102$\pm$0.055 & 0.711$\pm$0.065 & 0.715$\pm$0.062 \\
	Probability-Weighted Fusion Model & \textbf{0.888$\pm$0.026} & \textbf{0.862$\pm$0.058} & \textbf{0.877$\pm$0.065} & \textbf{0.137$\pm$0.058} & \textbf{0.103$\pm$0.049} & \textbf{0.774$\pm$0.056} & \textbf{0.771$\pm$0.055} \\
	Transformer(HED Parameters)   & 0.866$\pm$0.022 & 0.832$\pm$0.045 & 0.857$\pm$0.066 & 0.167$\pm$0.045 & 0.126$\pm$0.051 & 0.730$\pm$0.049 & 0.726$\pm$0.046 \\
	MViT(Four-Type NP Maps) & 0.827$\pm$0.035 & 0.792$\pm$0.055 & 0.800$\pm$0.092 & 0.207$\pm$0.055 & 0.154$\pm$0.058 & 0.646$\pm$0.081 & 0.644$\pm$0.076 \\
	\enddata
	\tablecomments{The best value in each column is highlighted in bold.}
\end{deluxetable*}

\begin{deluxetable}{l c c}
	\tablecaption{Comparison of Probabilistic Prediction Performance between Multimodal Fusion Models Using HED Parameters and NP Maps and Baseline Models \label{tab:BSS of fusion}}
	\tabletypesize{\scriptsize}
	\tablewidth{0pt}
	\tablehead{
		\colhead{\multirow{2}{*}{\makecell[c]{Model}}} & \multicolumn{2}{c}{Metric} \\
		\cline{2-3}
		& \colhead{BS} & \colhead{BSS}
	}
	\startdata
	Cross-Attention Fusion Model & 0.101$\pm$0.021 & 0.581$\pm$0.087 \\
	Probability-Weighted Fusion Model & \textbf{0.093$\pm$0.013} & \textbf{0.616$\pm$0.056} \\
	Transformer(HED Parameters)   & 0.099$\pm$0.009 & 0.591$\pm$0.037   \\
	MViT(Four-Type NP Maps) & 0.119$\pm$0.020 & 0.506$\pm$0.084 \\
	\enddata
	\tablecomments{The best value in each column is highlighted in bold.}
\end{deluxetable}

\subsection{Interpretability Analysis of the Probability-weighted Fusion Model}\label{subsec:模型可解释性分析}

Based on the performance comparison results in Section~\ref{subsec:多模态融合预测性能}, the probability-weighted fusion model achieves the best performance in both categorical and probabilistic prediction.
This model effectively integrates information from different modalities by combining the output probabilities of the Transformer model using HED parameters and the MViT model using four types of NP maps.
This subsection first conducts interpretability analyses of the two member models of the probability-weighted fusion model to characterize the information learned by the models from HED parameters and NP maps.
On this basis, we further analyze the prediction process of the fusion model to investigate the reasons for its performance improvement.

In this study, we employ the SHAP method \citep{lundberg2017unifiedapproachinterpretingmodel} to analyze the impact of six HED parameters on the predicted probability of the Transformer model.
The SHAP method is an effective tool for interpreting the results of machine learning models. 
SHAP values reveal how each HED parameter influences the model output.
SHAP values can be either positive or negative. 
A positive SHAP value indicates that the parameter increases the probability of the positive class predicted by the model, whereas a negative SHAP value indicates that the parameter decreases the probability of the positive class predicted by the model.
The absolute magnitude of the SHAP value reflects the strength of the influence exerted by the HED parameter on the predicted probability of the Transformer model.

\begin{figure}[ht!]
	\centering
	\includegraphics[width=0.8\linewidth]{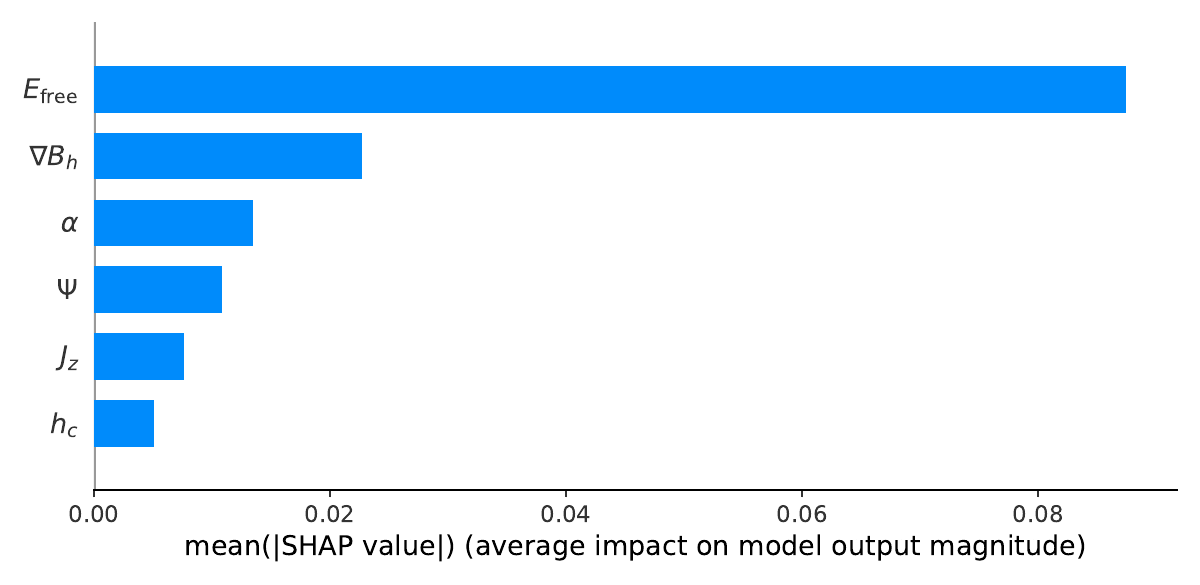}
	\caption{A bar chart presents the global importance of the six HED parameters for the Transformer model on one testing set from 10 CV data sets.}
	\label{fig:SHAP_bar}
\end{figure}

\begin{figure}[ht!]
	\centering
	\includegraphics[width=0.8\linewidth]{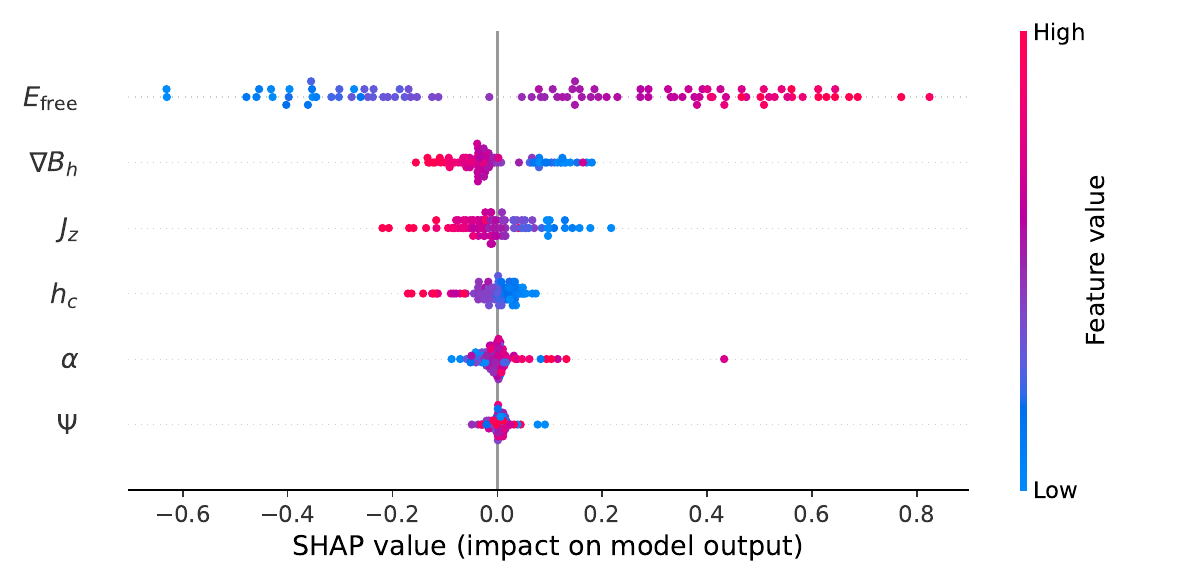}
	\caption{A beeswarm plot illustrating the effect of the six HED parameters on the Transformer model for each AR.}
	\label{fig:SHAP_beeswarm}
\end{figure}

Figure~\ref{fig:SHAP_bar} presents the global importance of the HED parameters for the Transformer model on one testing set from 10 CV data sets.
The $x$-axis represents the mean SHAP value, and the $y$-axis lists the six HED parameters in descending order of importance.
The global mean SHAP value of each parameter is obtained by first summing the SHAP values of that parameter across all time steps for each AR in the testing set, and then averaging the resulting values across all ARs.
As shown in Figure~\ref{fig:SHAP_bar}, the mean SHAP value of $E_{\mathrm{free}}$ is higher than those of the other parameters, indicating that $E_{\mathrm{free}}$ has the greatest influence on the flare prediction of the Transformer model.
Furthermore, we find that $E_{\mathrm{free}}$ consistently ranks first in importance across different CV data sets, suggesting that the contribution of $E_{\mathrm{free}}$ to the model prediction is both stable and important.
Figure~\ref{fig:SHAP_beeswarm} presents a beeswarm plot illustrating the effect of the six HED parameters on the Transformer model for each AR.
The $x$-axis represents the SHAP values of HED parameters for each AR.
The colors of scatter points reflect the relative magnitude of the HED parameter values.
As shown in Figure~\ref{fig:SHAP_beeswarm}, larger values of $E_{\mathrm{free}}$ tend to be associated with higher SHAP values, indicating a stronger positive effect on the probability of the positive class predicted by the Transformer model.
Conversely, smaller values of $E_{\mathrm{free}}$ tend to be associated with lower SHAP values, indicating a negative effect on the predicted probability of the positive class. 
This phenomenon indicates that $E_{\mathrm{free}}$ has a significant influence on the prediction probability of the Transformer model.
Based on the results of SHAP interpretability analysis shown in Figures~\ref{fig:SHAP_bar} and~\ref{fig:SHAP_beeswarm}, $E_{\mathrm{free}}$ is identified as the most important HED parameter in the Transformer model.
This result is consistent with \citet{Li_2024}.
Notably, our study uses the SHAP method, whereas their study employs recursive feature elimination.
These consistent findings further highlight the importance of $E_{\mathrm{free}}$ in solar flare prediction based on HED parameters.

\begin{figure*}[htbp]
	\centering
	
	\newcommand{\imgH}{3.8cm}
	
	\begin{subfigure}[b]{0.30\textwidth}
		\centering
		\includegraphics[height=\imgH]{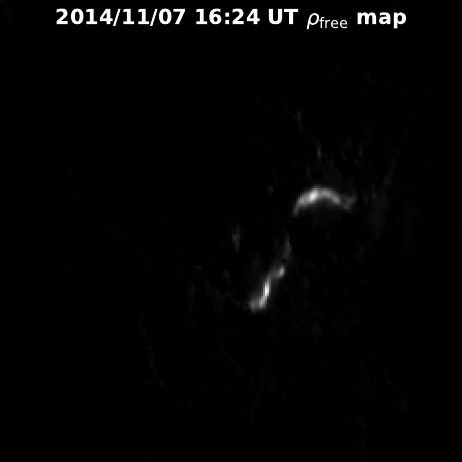}
		\caption{}
	\end{subfigure}
	\hfill
	\begin{subfigure}[b]{0.30\textwidth}
		\centering
		\includegraphics[height=\imgH]{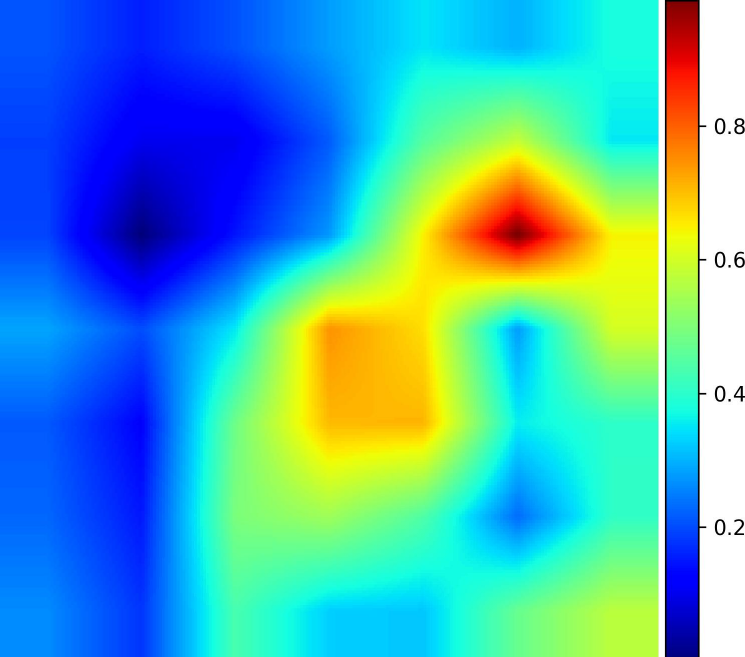}
		\caption{}
	\end{subfigure}
	\hfill
	\begin{subfigure}[b]{0.30\textwidth}
		\centering
		\includegraphics[height=\imgH]{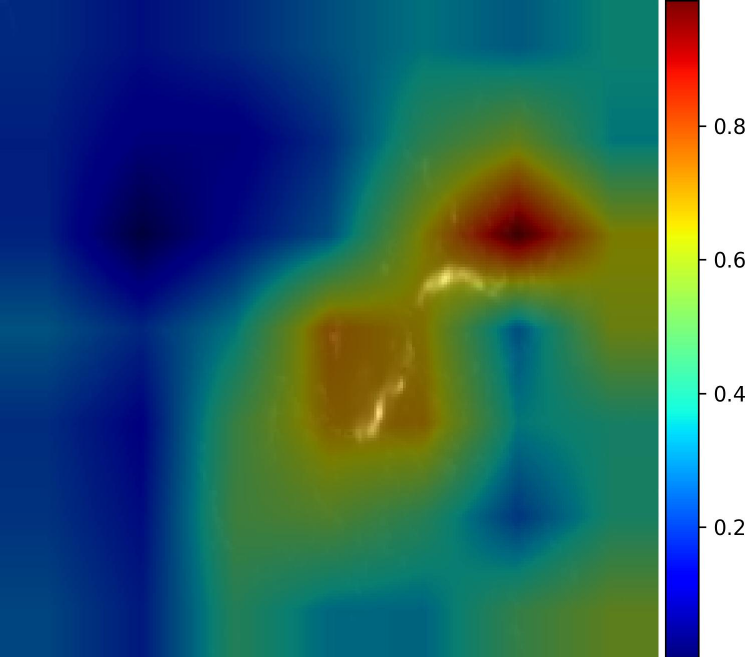}
		\caption{}
	\end{subfigure}
	
	\vspace{0.4em}
	
	\begin{subfigure}[b]{0.30\textwidth}
		\centering
		\includegraphics[height=\imgH]{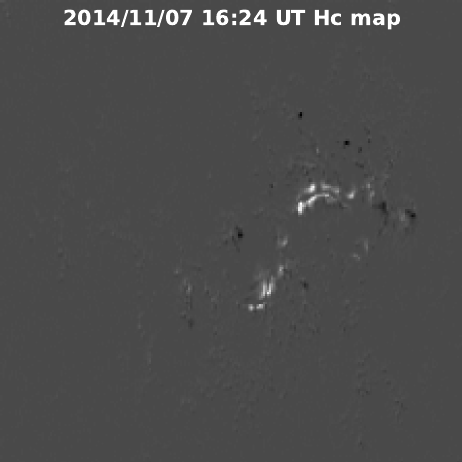}
		\caption{}
	\end{subfigure}
	\hfill
	\begin{subfigure}[b]{0.30\textwidth}
		\centering
		\includegraphics[height=\imgH]{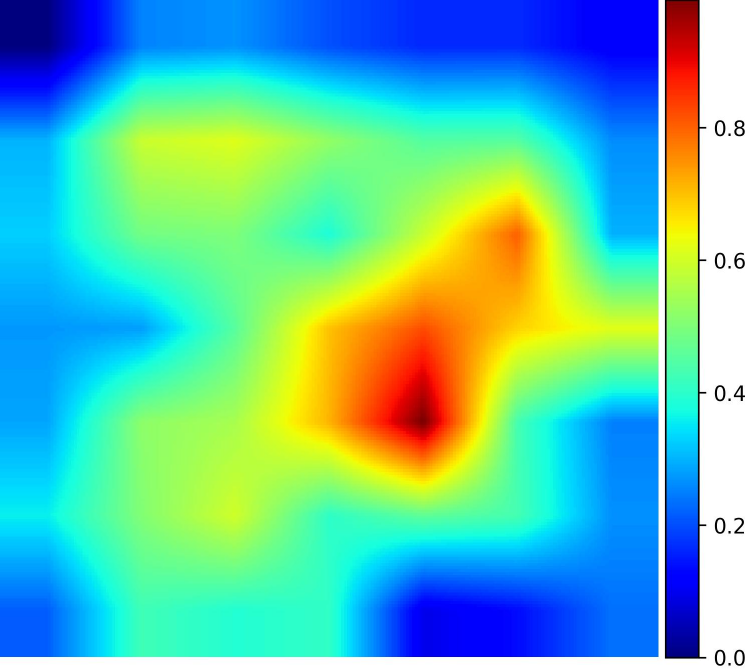}
		\caption{}
	\end{subfigure}
	\hfill
	\begin{subfigure}[b]{0.30\textwidth}
		\centering
		\includegraphics[height=\imgH]{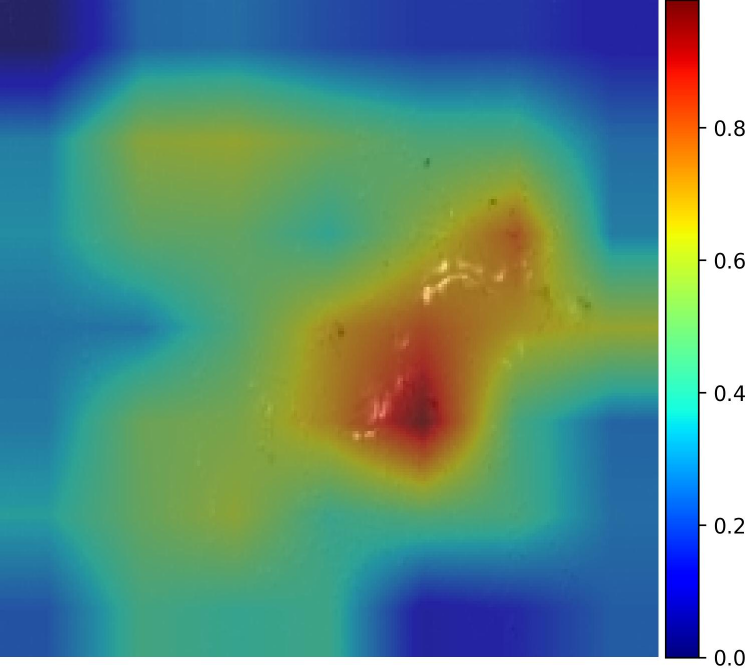}
		\caption{}
	\end{subfigure}
	
	\vspace{0.4em}
	
	\begin{subfigure}[b]{0.30\textwidth}
		\centering
		\includegraphics[height=\imgH]{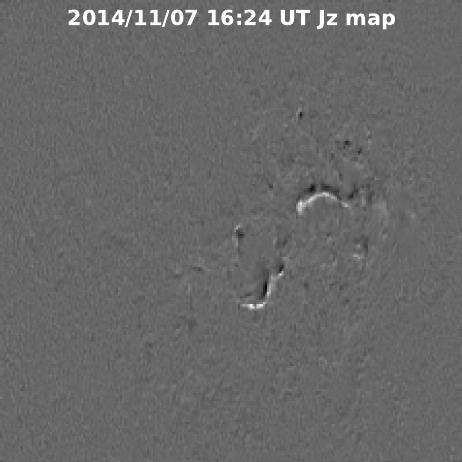}
		\caption{}
	\end{subfigure}
	\hfill
	\begin{subfigure}[b]{0.30\textwidth}
		\centering
		\includegraphics[height=\imgH]{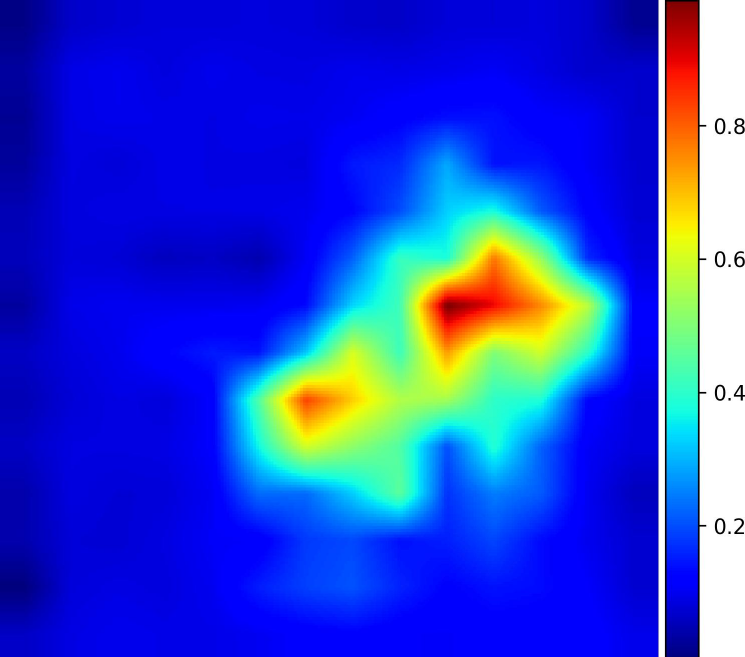}
		\caption{}
	\end{subfigure}
	\hfill
	\begin{subfigure}[b]{0.30\textwidth}
		\centering
		\includegraphics[height=\imgH]{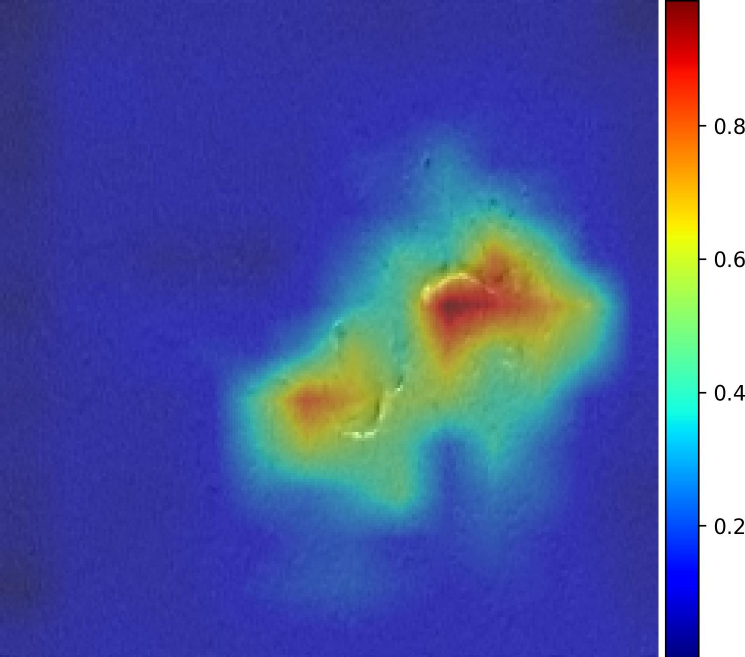}
		\caption{}
	\end{subfigure}
	
	\vspace{0.4em}
	
	\begin{subfigure}[b]{0.30\textwidth}
		\centering
		\includegraphics[height=\imgH]{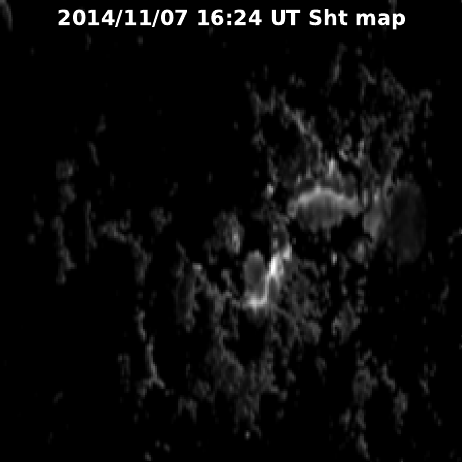}
		\caption{}
	\end{subfigure}
	\hfill
	\begin{subfigure}[b]{0.30\textwidth}
		\centering
		\includegraphics[height=\imgH]{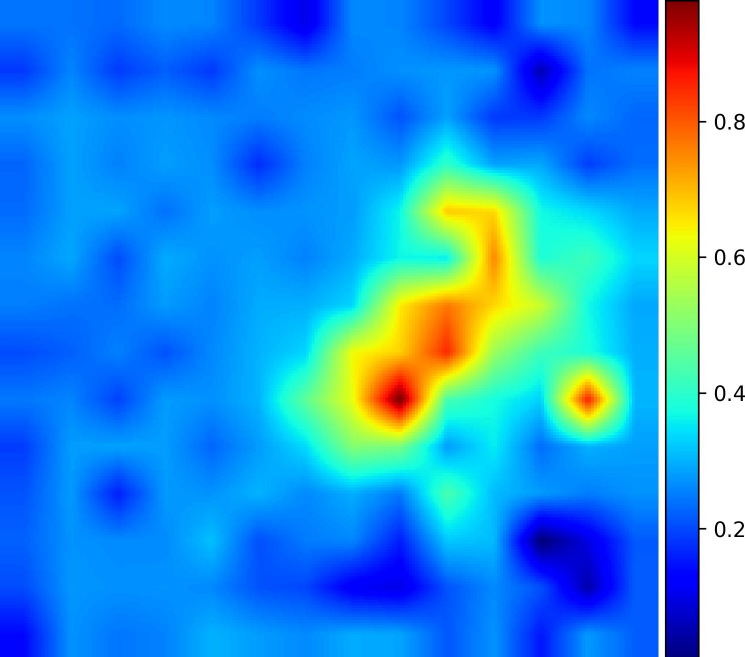}
		\caption{}
	\end{subfigure}
	\hfill
	\begin{subfigure}[b]{0.30\textwidth}
		\centering
		\includegraphics[height=\imgH]{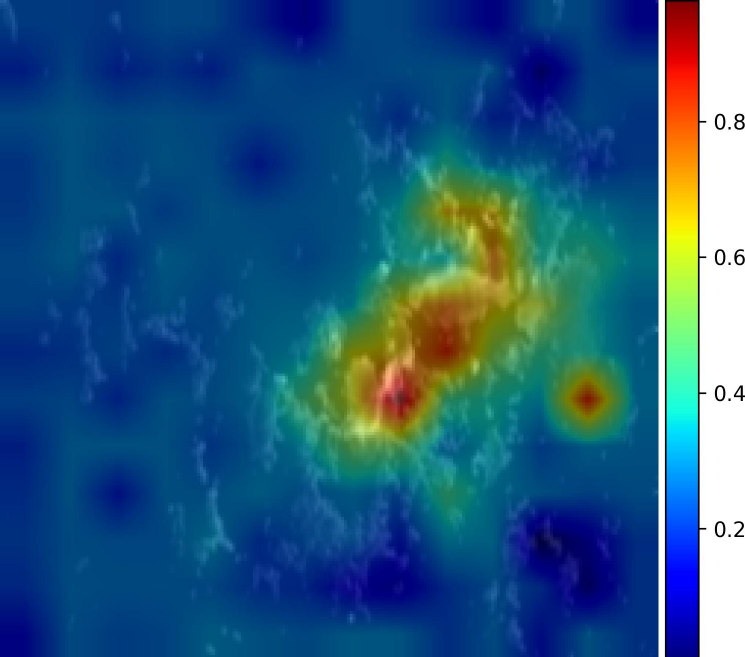}
		\caption{}
	\end{subfigure}
	
	\caption{The four types of NP maps, corresponding heat maps, and regions of interest highlighted by the MViT model. AR 12205 produced an X-class solar flare at 16:24 on 2014 November 7. Panel (a) shows the $\rho_{\mathrm{free}}$ map of this AR, while panel (b) presents the corresponding heat map generated by the MViT model. Panel (c) is obtained by overlaying panels (a) and (b). Similarly, panels (d), (e), and (f), panels (g), (h), and (i), and panels (j), (k), and (l) correspond to the Hc, Jz, and Sht data, respectively.}
	
	\label{fig:hed_visualization}
	
\end{figure*}

Although the MViT model using four types of NP maps underperforms the Transformer model using HED parameters in categorical and probabilistic prediction, the probability-weighted fusion model still achieves further performance improvement by combining their output probabilities. 
In this study, we employ Grad-CAM++ (\citeauthor{Chattopadhay_2018}, \citeyear{Chattopadhay_2018}) to visualize the regions of interest of the MViT model in four types of NP maps.
Figure~\ref{fig:hed_visualization} illustrates the four types of NP maps, their corresponding heat maps, and the regions of interest highlighted by the MViT model for AR 12205.
We observe that the regions of interest highlighted by the MViT model in different types of NP maps are primarily concentrated in areas exhibiting pronounced local contrast variations or texture features. 
Although the four types of NP maps represent the spatial distributions of different physical quantities, the model consistently focuses on the core regions associated with flare occurrences.

To investigate the relationship between the spatial representations learned by the MViT model from NP maps and the HED parameters, we follow a methodology similar to that of \citet{Yi_2021}.
We define the mean value of the Grad-CAM++ heat map as the model response intensity for a given NP map, hereafter referred to as the Grad-CAM++ value.
Then, we analyze the correlation between Grad-CAM++ values and HED parameters across TP, FP, and FN samples in the testing set, and quantify it using the Spearman rank correlation coefficient.
These samples are selected because they reflect the behavior of the model in predicting the positive class, following the approach adopted by \citet{Yi_2021}.
The absolute values of the Spearman rank correlation coefficients between the Grad-CAM++ values of the four types of NP maps and the six HED parameters are reported in Table~\ref{tab:gradcam++_correlation}.
The correlation coefficient between the Grad-CAM++ values of $\rho_{\mathrm{free}}$ maps and $E_{\mathrm{free}}$ is 0.607, and that between the Grad-CAM++ values of Jz maps and $E_{\mathrm{free}}$ is 0.547, indicating relatively strong correlations.
The Grad-CAM++ values of the Sht maps and Hc maps show moderate correlations with $E_{\mathrm{free}}$, with correlation coefficients of 0.473 and 0.397, respectively.
In contrast, the Grad-CAM++ values for the four types of NP maps show generally weak correlations with $\Psi$, $J_z$, $h_c$, $\alpha$, and $\nabla B_{h}$.
These results indicate partial overlap in the information provided by NP maps and HED parameters, suggesting that the two kinds of data may characterize different aspects of information within HED regions.
Considering the improved prediction performance achieved by the probability-weighted fusion model, we infer that NP maps and HED parameters may contain complementary information.

\begin{deluxetable}{l c c c c c c}
	\tablecaption{Absolute Spearman correlation coefficients between Grad-CAM++ Values of the Four Types of NP Maps and the Six HED Parameters\label{tab:gradcam++_correlation}}
	
	\tablehead{
		\colhead{NP Map Types} & \colhead{$\Psi$} & \colhead{$J_z$} & \colhead{$E_{\mathrm{free}}$} & \colhead{$h_c$} & \colhead{$\alpha$} & \colhead{$\nabla B_{h}$}
	}
	
	\startdata
	$\rho_{\mathrm{free}}$ Maps   & 0.221 & 0.243 & \textbf{0.607} & 0.185 & 0.161 & 0.125 \\
	Jz Maps       & 0.162 & 0.196 & \textbf{0.547} & 0.135 & 0.164 & 0.122 \\
	Sht Maps      & 0.082 & 0.189 & \textbf{0.473} & 0.185 & 0.095 & 0.143 \\
	Hc Maps       & 0.156 & 0.153 & \textbf{0.397} & 0.151 & 0.196 & 0.140 \\
	\enddata
	
\end{deluxetable}

We further analyze the prediction process of the probability-weighted fusion model.
In solar flare prediction, for a given AR, the fusion model exhibits three distinct behaviors.
When both member models, namely the Transformer model using HED parameters and the MViT model using the four types of NP maps, produce correct predictions, the fusion model also yields a correct prediction. 
Conversely, when both models predict incorrectly, the fusion model likewise produces an incorrect prediction.
When the two member models produce inconsistent predictions, the fusion model integrates the predicted probabilities from different member models, which may help reduce errors from individual models and lead to a more accurate final prediction.
Therefore, the following analysis focuses on the ARs where the two member models produce inconsistent predictions.
We randomly select the CV data set indexed 0 from the 10 CV data sets and conduct a case study on its testing set.
Table~\ref{tab:A1} in the Appendix lists the ARs in this testing set where at least one member model predicts incorrectly, together with the corresponding prediction results of the fusion model for these ARs.
In the testing set of the CV data set with index 0, there are six ARs where the Transformer using HED parameters makes incorrect predictions while the MViT using four types of NP maps makes correct predictions. 
Among these six ARs, five ARs are correctly predicted by the fusion model. 
In contrast, there are 13 ARs where the MViT using four types of NP maps makes incorrect predictions while the Transformer using HED parameters makes correct predictions. 
Among these 13 ARs, 11 ARs are correctly predicted by the fusion model.
We observe that a portion of the ARs that are incorrectly predicted by the individual member models are correctly predicted by the probability-weighted fusion model.
Specifically, on the testing set of the CV data set indexed as 0, the fusion model achieves a TSS of 0.753, outperforming the Transformer using HED parameters with a TSS of 0.693 and the MViT using four types of NP maps with a TSS of 0.539.
This result indicates that the fusion model effectively integrates the complementary predictive probabilities from the two member models through probability weighting, thereby improving overall performance.
We hypothesize that this probabilistic-level complementarity may be associated with the spatial structural information provided by NP maps, which is not fully represented by HED parameters.

\section{Conclusions and Discussions} \label{sec:Conclusions and Discussions}

In this study, we construct four kinds of data sets based on HED parameters, NP maps, SHARP parameters, and SHARP magnetograms.
We develop two deep learning models for predicting $\ge$M-class solar flares within 24 hr, including the Transformer model using parameters and the MViT model using images.
We use the TSS and BSS as the primary metrics to evaluate the categorical and probabilistic forecasting performance of these models, respectively.
First, to evaluate the effectiveness of different kinds of data inputs for solar flare prediction, we compare the predictive performance of models using HED parameters, SHARP parameters, NP maps, and SHARP magnetograms.
To the best of our knowledge, this is the first study to apply NP maps to solar flare prediction.
Subsequently, we develop a cross-attention fusion model and a probability-weighted fusion model using HED parameters and NP maps, and evaluate their performance in categorical and probabilistic prediction.
Finally, for the probability-weighted fusion model, we apply SHAP and Grad-CAM++ to explain its member models, namely the Transformer model using HED parameters and the MViT model using four types of NP maps.

The main results of this study are summarized as follows:
(1) Models using NP maps consistently outperform those using SHARP magnetograms.
In addition, the model using four types of NP maps achieves TSS and BSS values of $0.646\pm0.081$ and $0.506\pm0.084$, respectively, showing superior or comparable performance in both categorical and probabilistic prediction compared with models using a single type of NP map.
(2) The model using HED parameters outperforms the model using SHARP parameters, achieving TSS and BSS values of $0.730\pm0.049$ and $0.591\pm0.037$, respectively.
(3) Models using HED parameters and models using NP maps each outperform both those using SHARP parameters and those using SHARP magnetograms.
Furthermore, models using HED parameters and SHARP parameters outperform those using NP maps and SHARP magnetograms, respectively.
(4) The probability-weighted fusion model outperforms the model using HED parameters and the model using four types of NP maps, achieving TSS and BSS values of $0.774\pm0.056$ and $0.616\pm0.056$, respectively.
Sensitivity analysis indicates that the prediction performance of the probability-weighted fusion model is robust to fusion weight perturbations in the range of ±0.1 around the optimal weight. 
The cross-attention fusion model does not outperform the model using HED parameters, but still outperforms the model using four types of NP maps.
(5) SHAP is applied to explain the Transformer model, which serves as an ensemble member of the probability-weighted fusion model.
The results indicate that $E_{\mathrm{free}}$ has the greatest impact on the model predictions, which is consistent with previous studies.
(6) The Grad-CAM++ visualizations show that the MViT model, an ensemble member of the probability-weighted fusion model, can focus on the core regions of solar flares across all four types of NP maps.
The correlation coefficients between the Grad-CAM++ values and $E_{\mathrm{free}}$ range from 0.397 to 0.607, indicating moderate to relatively strong correlations.
In contrast, the correlations with $\Psi$, $J_z$, $h_c$, $\alpha$, and $\nabla B_{h}$ are relatively weak. 
This indicates partial overlap in the information provided by NP maps and HED parameters.
Through the case study, the performance improvement of the probability-weighted fusion model indicates that the output probabilities of the two member models exhibit complementarity when integrated for solar flare prediction.
We infer that the complementarity may be associated with the spatial structural information provided by NP maps, which is not fully represented by HED parameters.

In our study, models using NP maps achieve better performance than those using SHARP magnetograms.
This advantage may be attributed to NP maps manifesting the magnetic field non-potentiality of ARs, closely related to the occurrence of solar flares \citep{WangJX1996,Sadykov_2017,Vasantharaju_2018}.
Previous studies have shown that large flares tend to occur in ARs with large amount of the total photospheric free energy density, large average shear angle, strong electric currents and current helicity near strong and highly sheared PILs \citep{Toriumi_2019,Liu2020RAA,LiTing_2024}.
Therefore, flare prediction models using NP maps may more effectively capture the information associated with flare occurrence.
In addition, models using HED parameters also outperform those using SHARP parameters, consistent with the results in \citet{Li_2024}.
This may be attributed to HED parameters being derived from HED regions that are more closely associated with flare activity, whereas SHARP parameters are mostly derived at the scale of entire ARs.
Furthermore, in the model performance comparison, we find that models using HED parameters outperform those using NP maps.
On the one hand, one possible explanation is that HED parameters incorporate the global statistical parameters $\alpha$ and $\nabla B_h$, which are not included in NP maps.
$\alpha$ and $\nabla B_h$ characterize the magnetic field twist and the horizontal magnetic field gradients within HED regions.
Magnetic twist has been shown to be closely associated with solar flare activity \citep{Hahn2005,Inoue2012}.
Similarly, the evolution of the horizontal magnetic field has been found to be closely associated with flare-related magnetic changes, particularly around PILs \citep{Liu2022,NawalAlanazi2026}.
The SHAP analysis reveals that $\alpha$ and $\nabla B_h$ have important contributions to model predictions, second only to $E_{\mathrm{free}}$.
However, since these two parameters are global statistical quantities without corresponding spatial distributions, no spatial maps can be generated from these parameters. 
Therefore, the information characterized by these parameters is not included in NP maps.
On the other hand, HED parameters are calculated from HED regions. In contrast, NP maps represent the spatial distributions of nonpotentiality parameters within the entire ARs.
Therefore, HED parameters may provide information that is more closely associated with flare occurrence, leading to better predictive performance.

The probability-weighted fusion model further improves predictive performance by combining the prediction probabilities from the Transformer model using HED parameters and the MViT model using four types of NP maps. 
We hypothesize that the performance improvement may primarily arise from two aspects.
On the one hand, the model performs fusion at the decision level by combining the output probabilities of the two member models to obtain the final prediction probability. 
This approach avoids the need for complex cross-modal feature interaction modeling at intermediate layers to some extent, thereby potentially reducing the difficulty of model optimization.
On the other hand, decision-level fusion is typically suitable for scenarios in which each modality exhibits strong independent predictive capability \citep{SHAO2026104103}.
In our study, both the Transformer using HED parameters and the MViT using four types of NP maps achieve strong performance in both categorical and probabilistic prediction.
In the case study of the probability-weighted fusion model, we find that when the two member models produce correct predictions for a given AR, the fusion model can also yield a correct prediction.
More importantly, when the two member models produce inconsistent predictions for a given AR, the fusion model can generally integrate the predicted probabilities from the two models to achieve a more accurate prediction.
The performance improvement of the probability-weighted fusion model may be attributed to the complementarity between the predicted probabilities output by the two member models.
Furthermore, the correlation analysis between the Grad-CAM++ values of the four types of NP maps and the six HED parameters indicates that the information represented by NP maps and that represented by HED parameters partially overlap but are not identical.
We infer that the complementarity between the predicted probabilities of the two member models may arise from the spatial structural information provided by NP maps, which is not fully represented by HED parameters.

Compared with recent studies on solar flare prediction, we develop a cross-attention fusion model and a probability-weighted fusion model based on HED parameters and NP maps for $\geq$M-class flare prediction within 24 hr.
Unlike most recent studies that adopt SHARP magnetic parameters or SHARP magnetograms as model inputs \citep{Wang2020LSTM,Abduallah2023,Guastavino2022,RIGGI2026101042}, we use HED parameters and NP maps derived from HED regions.
In addition, some recent studies use a single type of data as model input for solar flare prediction \citep{Grim2024,AzizianFoumani2026,Alatoom2026}.
In contrast, the multimodal fusion methods used in our study integrate information contained in different data modalities for solar flare prediction.
In recent years, several studies have also applied multimodal fusion methods to solar flare prediction.
Some studies adopt feature-level fusion strategies for solar flare prediction, using a dual-branch architecture to extract features from different modalities. The extracted features are fed into a feature fusion module for interactive modeling, and the fused features are used to make the final predictions \citep{Li2024STCNet,DoriaRosales2026,Zhao_2026,MingLi_2026}.
Other studies adopt decision-level fusion for solar flare prediction, combining the prediction probabilities of multiple models to obtain the final prediction results \citep{Guerra2020,Tang_2021,Pandey2022,van_der_Sande_2023,Khani2025CogMI}.
Specific approaches include taking the median of prediction probabilities, probability weighting, probability averaging, and others.
Similar to the aforementioned studies, we develop two fusion models using feature-level and decision-level fusion strategies, respectively.
However, our fusion models employ advanced architectures in both branches, with a Transformer for feature extraction from HED parameters and an MViT for feature extraction from NP maps, which may improve feature extraction from different modalities.

In our future work, we plan to incorporate additional solar flare observational data into multimodal fusion prediction.
We plan to utilize the data provided by the Chinese H$\alpha$ Solar Explorer (\citealt{LiC_2019, Fang2022}), the Chinese Advanced Space-based Solar Observatory (ASO-S) (\citealt{Gan2023}), and the Lagrange-V Solar Observatory (Chinese nickname: Xihe-2; \citealt{Fang2024}).
In addition, our future work may explore a wider range of fusion strategies to further improve solar flare forecasting performance.
As both available data and fusion strategies continue to evolve, integrating the multimodal fusion models into real-time flare forecasting systems is expected to further enhance the operational capability of space weather forecasting.

\begin{acknowledgments}
	
We gratefully acknowledge the SDO science team for providing the observational data used in this study. This work is supported by the National Natural Science Foundation of China (grant No. 12473056), the B-type Strategic Priority Program of the Chinese Academy of Sciences (grant No. XDB0560000), the Natural Science Foundation of Jiangsu Province, China (grant No. BK20241830), the Qing Lan Project, and the Specialized Research Fund for State Key Laboratory of Solar Activity and Space Weather.

\end{acknowledgments}

\section*{Data Availability}

The data and code used in this study are available at \citet{Zheng2026Dataset}

\appendix

\setcounter{table}{0}

\renewcommand{\thetable}{A\arabic{table}}

\begin{table}[htbp]
	\centering
	\caption{Performance comparison of the four models trained with different loss functions.\label{tab:loss_comparison}}
	\scriptsize
	\setlength{\tabcolsep}{2.5pt} 
	\begin{tabular}{lcccccccc}
		
		\hline\hline
		Model & Loss Function & Accuracy & Precision & Recall & FAR & FPR & TSS & HSS \\
		\midrule
		\multirow{3}{2.5cm}{Transformer (HED Parameters)}
		& WCE & \(0.866\pm0.022\) & \(0.832\pm0.045\) & \(\mathbf{0.857\pm0.066}\) & \(0.167\pm0.045\) & \(0.126\pm0.051\) & \(\mathbf{0.730\pm0.049}\) & \(\mathbf{0.726\pm0.046}\) \\
		& FL  & \(\mathbf{0.867\pm0.024}\) & \(\mathbf{0.843\pm0.069}\) & \(0.847\pm0.066\) & \(\mathbf{0.156\pm0.069}\) & \(\mathbf{0.119\pm0.063}\) & \(0.727\pm0.047\) & \(0.726\pm0.048\) \\
		& CBL & \(0.862\pm0.026\) & \(0.831\pm0.063\) & \(0.852\pm0.076\) & \(0.168\pm0.063\) & \(0.130\pm0.063\) & \(0.722\pm0.055\) & \(0.718\pm0.053\) \\
		\midrule
		\multirow{3}{2.5cm}{MViT (Four-Type NP Maps)} 
		& WCE & \(0.827\pm0.035\) & \(0.792\pm0.055\) & \(\mathbf{0.800\pm0.092}\) & \(0.207\pm0.055\) & \(0.154\pm0.058\) & \(0.646\pm0.081\) & \(0.644\pm0.076\) \\
		& FL  & \(\mathbf{0.834\pm0.033}\) & \(\mathbf{0.823\pm0.080}\) & \(0.785\pm0.091\) & \(\mathbf{0.176\pm0.080}\) & \(\mathbf{0.130\pm0.079}\) & \(\mathbf{0.654\pm0.068}\) & \(\mathbf{0.657\pm0.068}\) \\
		& CBL & \(0.827\pm0.036\) & \(0.792\pm0.055\) & \(0.800\pm0.092\) & \(0.207\pm0.055\) & \(0.153\pm0.056\) & \(0.646\pm0.081\) & \(0.645\pm0.076\) \\
		\midrule
		\multirow{3}{2.5cm}{Cross-Attention Fusion Model} 
		& WCE & \(\mathbf{0.862\pm0.029}\) & \(0.857\pm0.061\) & \(\mathbf{0.812\pm0.080}\) & \(0.142\pm0.061\) & \(0.102\pm0.055\) & \(\mathbf{0.711\pm0.065}\) & \(\mathbf{0.715\pm0.062}\) \\
		& FL  & \(0.860\pm0.026\) & \(\mathbf{0.904\pm0.054}\) & \(0.749\pm0.087\) & \(\mathbf{0.095\pm0.054}\) & \(\mathbf{0.060\pm0.041}\) & \(0.689\pm0.067\) & \(0.705\pm0.059\) \\
		& CBL & \(0.856\pm0.038\) & \(0.855\pm0.068\) & \(0.794\pm0.077\) & \(0.144\pm0.068\) & \(0.100\pm0.056\) & \(0.695\pm0.081\) & \(0.701\pm0.079\) \\
		\midrule
		\multirow{3}{2.5cm}{Probability-Weighted Fusion Model} 
		& WCE & \(0.888\pm0.026\) & \(0.862\pm0.058\) & \(\mathbf{0.877\pm0.065}\) & \(0.137\pm0.058\) & \(0.103\pm0.049\) & \(\mathbf{0.774\pm0.056}\) & \(0.771\pm0.055\) \\
		& FL  & \(\mathbf{0.890\pm0.023}\) & \(\mathbf{0.874\pm0.058}\) & \(0.867\pm0.063\) & \(\mathbf{0.125\pm0.058}\) & \(\mathbf{0.092\pm0.046}\) & \(0.773\pm0.049\) & \(\mathbf{0.774\pm0.047}\) \\
		& CBL & \(0.883\pm0.029\) & \(0.865\pm0.061\) & \(0.862\pm0.094\) & \(0.134\pm0.061\) & \(0.101\pm0.054\) & \(0.761\pm0.070\) & \(0.759\pm0.063\) \\
		\hline
	\end{tabular}
	
	\vspace{2mm}
	\footnotesize
	\parbox{\linewidth}{
		Note: WCE, FL, and CBL stand for weighted cross-entropy, focal loss, and class-balanced loss, respectively. The best value for each model is highlighted in bold.}
\end{table}

\begin{table*}[htbp]
	\centering
	\caption{Prediction Results of the Probability-Weighted Fusion Model for ARs Misclassified by Member Models in the Testing Set of the CV Data Set Indexed as 0}
	\label{tab:A1}
	
	\small
	\begin{tabular}{ccccccccc}
		\hline\hline
		AR & Label & $p_{\mathrm{param}}$ & $\mathrm{param\_pred}$ &
		$p_{\mathrm{map}}$ & $\mathrm{map\_pred}$ &
		$p_{\mathrm{fusion}}$ & $\mathrm{fusion\_pred}$ \\
		\hline
		11362 & 0 & 0.0012 & 0 & 0.5417 & 1 & 0.1401 & 0 \\
		12322 & 0 & 0.0224 & 0 & 0.5216 & 1 & 0.1507 & 0 \\
		13157 & 0 & 0.5199 & 1 & 0.0428 & 0 & 0.3973 & 0 \\
		12367 & 0 & 0.0530 & 0 & 0.6550 & 1 & 0.2077 & 0 \\
		13518 & 0 & 0.2782 & 0 & 0.5158 & 1 & 0.3392 & 0 \\
		11261 & 1 & 0.4437 & 0 & 0.8667 & 1 & 0.5524 & 1 \\
		13621 & 0 & 0.5198 & 1 & 0.0499 & 0 & 0.3990 & 0 \\
		13555 & 0 & 0.2241 & 0 & 0.5166 & 1 & 0.2993 & 0 \\
		11389 & 1 & 0.7311 & 1 & 0.3004 & 0 & 0.6204 & 1 \\
		13720 & 1 & 0.7212 & 1 & 0.4188 & 0 & 0.6435 & 1 \\
		13671 & 1 & 0.7086 & 1 & 0.3077 & 0 & 0.6056 & 1 \\
		13648 & 1 & 0.8654 & 1 & 0.2803 & 0 & 0.7151 & 1 \\
		12882 & 1 & 0.4769 & 0 & 0.6776 & 1 & 0.5285 & 1 \\
		13425 & 1 & 0.6758 & 1 & 0.0549 & 0 & 0.5162 & 1 \\
		12130 & 1 & 0.4649 & 0 & 0.6441 & 1 & 0.5110 & 1 \\
		11900 & 1 & 0.9056 & 1 & 0.3356 & 0 & 0.7591 & 1 \\
		\hline
		11882 & 1 & 0.4150 & 0 & 0.5963 & 1 & 0.4616 & 0 \\
		11532 & 1 & 0.6173 & 1 & 0.0659 & 0 & 0.4756 & 0 \\
		13445 & 1 & 0.5542 & 1 & 0.2929 & 0 & 0.4870 & 0 \\
		\hline
		11891 & 1 & 0.1869 & 0 & 0.0546 & 0 & 0.1529 & 0 \\
		11226 & 0 & 0.6762 & 1 & 0.6124 & 1 & 0.6598 & 1 \\
		13528 & 0 & 0.5314 & 1 & 0.5425 & 1 & 0.5342 & 1 \\
		12217 & 0 & 0.5321 & 1 & 0.5446 & 1 & 0.5353 & 1 \\
		12835 & 0 & 0.5706 & 1 & 0.6731 & 1 & 0.5969 & 1 \\
		12449 & 1 & 0.0661 & 0 & 0.0218 & 0 & 0.0547 & 0 \\
		12824 & 1 & 0.2354 & 0 & 0.4134 & 0 & 0.2812 & 0 \\
		13703 & 1 & 0.2213 & 0 & 0.2016 & 0 & 0.2162 & 0 \\
		\hline
	\end{tabular}
	
	\vspace{2mm}
	\footnotesize
	\parbox{\linewidth}{
	Note: Label denotes the true label of each AR. $p_{\mathrm{param}}$ and $\mathrm{param\_pred}$ denote the output probability and predicted label of the model based on HED parameters, respectively. $p_{\mathrm{map}}$ and $\mathrm{map\_pred}$ denote the output probability and predicted label of the model based on four types of NP maps, respectively. $p_{\mathrm{fusion}}$ and $\mathrm{fusion\_pred}$ denote the output probability and predicted label of the probability-weighted fusion model, respectively. For AR11362–AR11900 (16 ARs), the two member models produce inconsistent predictions, while the fusion model predicts correctly; for AR11882–AR13445 (3 ARs), the two member models also produce inconsistent predictions, but the fusion model predicts incorrectly; and for AR11891–AR13703 (8 ARs), both member models make incorrect predictions, as does the fusion model.}
\end{table*}

\clearpage
\bibliography{references}{}
\bibliographystyle{aasjournalv7}



\end{document}